\documentclass[letterpaper,twocolumn,10pt]{article}
\usepackage{usenix2019_v3}

\usepackage{amsmath,amssymb}
\usepackage{graphicx}
\usepackage{booktabs}
\usepackage{multirow}
\usepackage{tabularx}
\usepackage{placeins}
\usepackage{listings}
\usepackage{xspace}
\usepackage{enumitem}
\usepackage{pifont}
\usepackage[font=small,labelfont=bf,skip=3pt]{caption}
\hypersetup{hidelinks}

\setlist{itemsep=1pt,topsep=2pt,parsep=0pt,leftmargin=*}
\newcommand{\sys}{AgentsOS\xspace}
\newcommand{\para}[1]{\smallskip\noindent\textbf{#1}\hspace{0.5em}}
\newcommand{\fault}[1]{\emph{#1}}

\graphicspath{{figures/pdf/}}

\begin{document}

\date{}
\title{\Large \bf AgentsOS: A Bare-Metal Rust OS Kernel for Multi-Agent Systems}

\author{%
{\rm Huanyu Qu}$^{1,2}$ \quad
{\rm Weihao Zhang}$^{3,4}$ \quad
{\rm Yitong Zhou}$^{3}$ \quad
{\rm Lukai Li}$^{5}$ \quad
{\rm Songchen Ma}$^{4,}$\thanks{Corresponding author: \texttt{songchenma@ust.hk}}\\[6pt]
\normalsize $^{1}$University of Macau \qquad $^{2}$Guangdong Institute of Intelligence Science and Technology\\
\normalsize $^{3}$AI Chip Center for Emerging Smart Systems \qquad $^{4}$The Hong Kong University of Science and Technology\\
\normalsize $^{5}$Tsinghua University%
}

\maketitle

\begin{abstract}
AI agents are evolving from single assistants into large teams of cooperating workers sharing one machine. Hosting them requires managing hundreds to thousands of event-driven agents efficiently and running agent-generated code inside task environments composed on the fly. Conventional kernels assume the opposite: pre-built programs and environments configured ahead of execution. Agents therefore run as user-space processes, fragmenting each agent's state and generated code across processes, interpreters, and sandboxes.

We present \sys, an operating system kernel rebuilt around AI agents. \sys centers the kernel on agents and combines three abstractions under one execution model, where an active agent runs a live program stream inside a runtime-composed environment. (1)~Long-lived \emph{agents} and transient \emph{activities} coordinate through a kernel-wide subscription index. (2)~Live \emph{program streams} splice newly generated assembly-level fragments directly into native execution and let agents revise upcoming fragments on the fly. (3)~Runtime-composed \emph{environments} act as task-specific \emph{on-demand kernels} that bind a task's memory regions and callable interfaces at runtime without a restart. Across 128-way Terminal-Bench tasks, \sys cuts peak memory by 3.4--9.9$\times$ and CPU by 1.7--5.4$\times$ over Codex and Claude Code (widening to 5.0--14.5$\times$ and 3.1--8.6$\times$ without model latency), and by 22$\times$ and 15$\times$ over DeepSeek Harness (\texttt{dsh}), which OOMs in the matched 32\,GB VM and requires 64\,GB. On production-trace replay, \sys scales to 10,000 agents in 643\,MB with 9.5--10.6$\times$ less CPU than a Linux \texttt{asyncio} VM (10.4--11.9$\times$ minus \texttt{libslirp}, 14--22$\times$ vs.\ CLIs).
\end{abstract}

\section{Introduction}
\label{sec:intro}

AI agents are moving from single interactive assistants to large teams of cooperating workers~\cite{autogen-colm24,metagpt-iclr24,aios-colm25}. Coding agents such as Codex and Claude Code run on a user's machine next to local files and tools and mostly call cloud large language models (LLMs) in a loop~\cite{codex-cli-2025,claude-code-2025}, and proactive (ambient) agents monitor system state and external events without waiting for user inputs~\cite{proactive-agent-iclr25,ambient-agents-2025}.

As agents scale from a handful of sessions to hundreds or thousands of workers on one host, they place two demands on the operating system (OS). First, at any moment most agents are waiting for an event, so the OS should manage agent identities and event-driven wake-ups natively and spend execution resources only while an agent runs without keeping a heavy process resident for each one. Second, agents increasingly work by generating code at runtime~\cite{codeact-icml24,swe-agent-neurips24,openhands-iclr25}, and recent AI systems can already synthesize low-level code, from assembly routines to compute kernels~\cite{alphadev-nature23,alphaevolve-arxiv25}. To avoid routing every generated step through interpreters, optimizing compilers, and fresh subprocesses built for static software, the OS should natively execute and confine runtime-generated low-level code, inserting new fragments into a running computation over the state earlier steps left in memory. The OS should also let an agent grow the task's execution environment at runtime, adding memory and system interfaces as generated code needs them without fixing them up front. Conventional kernels, built around static programs and fixed abstractions, leave both demands to user space.

\begin{figure}[t]
\centering
\includegraphics[width=\columnwidth]{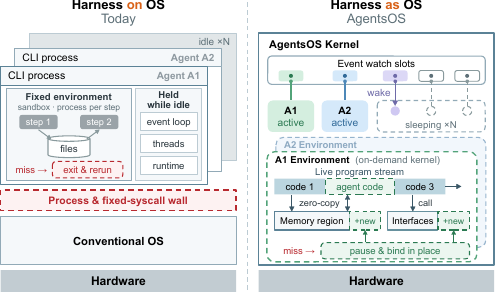}
\caption{Harness on OS and Harness as OS. Today (left), each agent runs as a CLI process on a conventional OS: every tool step starts a new process in a sandbox fixed when the task starts and passes state through files, while its threads and runtime stay resident during idle periods. \sys (right) implements these mechanisms in the kernel: agents attach to kernel event watch slots so an event wakes a sleeping agent. Each active agent runs a live program stream, including agent-generated code, inside its environment, an on-demand kernel that maps memory regions and interfaces, faulting to an agent on misses.}
\label{fig:harness}
\end{figure}

Today, an \emph{agent harness} handles both demands in user space by driving an agent's model loop and running its tool calls and event handlers in a sandbox. Codex and Claude Code each run their harness as an ordinary command-line interface (CLI) process, an arrangement we call \emph{Harness on OS} (Figure~\ref{fig:harness}, left). Prior work addresses parts of this stack. User-space agent frameworks manage context and LLM requests~\cite{memgpt-arxiv23,aios-colm25}, persistent runtimes avoid per-step process startup~\cite{jupyter-elpub16,openhands-iclr25}, and fast microVMs and unikernels shorten sandbox creation~\cite{firecracker-nsdi20,unikraft-eurosys21}. Yet each builds on conventional OS processes, high-level runtimes, or pre-configured images, leaving an agent's state and generated code split across separate layers. Established OS techniques provide the building blocks to rethink this stack. Single-address-space safe-language kernels run OS and application code in one privilege level without hardware mode switches~\cite{singularity-osr07,theseus-osdi20,redleaf-osdi20}, copy-and-patch code generation and software fault isolation (SFI) make it cheap to emit and confine low-level code~\cite{copy-and-patch-oopsla21,sfi-sosp93}, and Exokernel decouples low-level resource protection from task-specific OS abstractions~\cite{exokernel-sosp95}. These techniques were designed for pre-written software, not runtime-generated agent workloads.

This fragmentation comes from assumptions built for human-authored software. Conventional systems stack many layers between hardware and running code: processes, page tables, file descriptors, syscall tables, dynamic linkers, interpreters, containers, and now user-space harnesses. That deep stack makes sense when humans build static programs ahead of time and rely on coarse POSIX boundaries to compose them. When agents generate and adapt both code and resource bindings at runtime, the system stack can be much flatter: native agents and kernel subscriptions replace per-agent processes and user-space event loops, live native streams avoid shells and interpreter subprocesses, and one dynamic binding table unifies separate POSIX tables, static sandboxes, and tool registries.

In this paper, we present \sys, a bare-metal Rust operating system kernel built around this flatter stack, an architecture we call \emph{Harness as OS} (Figure~\ref{fig:harness}). Building the harness into the kernel does not put language models on the kernel's fast path. Routine operations such as event matching and binding lookups remain fixed kernel code that never waits for a model, while agents run asynchronously when the events they subscribe to arrive. Under this architecture, an active agent runs a live program stream inside a runtime-composed environment.

To realize this model, \sys introduces three core kernel abstractions. (1)~\textbf{Agents and activities}: \sys separates a long-lived \emph{agent} identity from its transient execution instances, called \emph{activities}, and coordinates wake-ups through kernel-wide \emph{subscriptions} so idle agents hold no execution stack or active CPU state. (2)~\textbf{Program streams}: an activity runs a live \emph{program stream} of assembly-level fragments translated directly into native machine code without interpreters or per-step process startup, letting agents extend or revise upcoming code mid-run. (3)~\textbf{Environments as on-demand kernels}: an \emph{environment} maps names to the memory regions and callable interfaces visible to a task, letting agents bind or rebind resources and OS interfaces at runtime without restart.

In summary, this paper makes three contributions:

\begin{itemize}
\item \textbf{Workload characterization and the Harness as OS architecture (\S\ref{sec:background}--\S\ref{sec:overview}).} Using a production multi-agent trace and measurements of Codex and Claude Code on Linux, we quantify the costs that agent concurrency, runtime-generated code, and runtime-composed environments impose on process-based OSes. We then propose Harness as OS, building harness mechanisms into the kernel while keeping routine paths off model latency.
\item \textbf{Agent-centric kernel abstractions and mechanisms (\S\ref{sec:agents}--\S\ref{sec:env}).} We decouple idle agent state from execution through a kernel-wide subscription index that exposes wake dependencies to the scheduler. For active tasks, the kernel translates generated low-level code directly into native execution governed by a unified binding table, pausing in place on missing code or resources so an agent can extend the program or environment without restarting.
\item \textbf{Bare-metal implementation and evaluation (\S\ref{sec:impl}--\S\ref{sec:eval}).} We build \sys from scratch in about 173K lines of Rust and open-source it.\footnote{\url{https://github.com/fingersnail/AgentOS}} On a production trace scaled to 10,000 agents, \sys fits in 643\,MB with sub-millisecond wakes and uses 9.5--10.6$\times$ less CPU than a same-spec Linux \texttt{asyncio} VM (10.4--11.9$\times$ minus \texttt{libslirp}, 14--22$\times$ vs.\ Codex and Claude Code). On 128-way Terminal-Bench~\cite{terminal-bench-2026}, \sys cuts memory by 3.4--9.9$\times$ and CPU by 1.7--5.4$\times$ over Codex and Claude Code under uniform model latency (22$\times$ less memory and 15$\times$ less CPU than DeepSeek Harness \texttt{dsh}, which OOMs in the matched 32\,GB VM and requires 64\,GB; 5.0--14.5$\times$ less memory and 3.1--8.6$\times$ less CPU vs.\ Codex and Claude Code under zero model delay, and 2.7--7.1$\times$ faster on lightweight tasks with 3.0--97$\times$ less guest CPU as native streams), and resolves missing-resource faults 109--124$\times$ faster than restarting on Linux.
\end{itemize}

Section~\ref{sec:impl} details the Rust implementation, \S\ref{sec:eval} evaluates both Linux compatibility and native program streams, \S\ref{sec:discussion}--\S\ref{sec:conclusion} discuss scope, related work, and limitations, and Appendices~\ref{app:primitives}--\ref{app:eval} provide the full primitive catalog, Stream ISA~v0 specification, runtime internals, and per-task evaluation tables.

\section{Agent Workloads and Their Cost}
\label{sec:background}

We characterize agent workloads with a production multi-agent trace and measure their cost on unmodified Linux. The trace\footnote{\url{https://anonymous.4open.science/r/multi-agent-execution-trace-44FD/}} covers 24 hours of a multi-agent platform and records topology and timing: 1,723 agents, 52,851 complete agent runs, and 156,567 events. On Linux, we measure default Codex and Claude Code~\cite{codex-cli-2025,claude-code-2025} against a local deterministic model stub that eliminates cloud-inference variance, and we time how a bubblewrap-sandboxed Python script recovers when it hits a missing command, module, or file mid-run.

\subsection{Many Agents, Mostly Idle}
\label{sec:bg-agents}

\begin{figure}[t]
\centering
\includegraphics[width=\columnwidth]{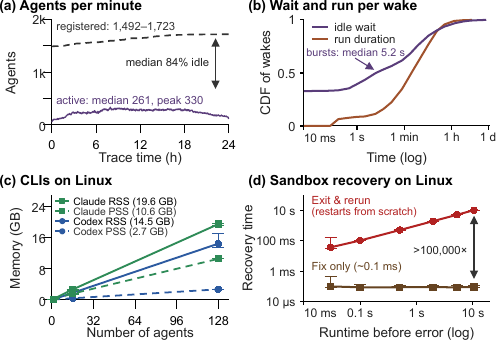}
\caption{Agent workloads and their cost on Linux. (a) Registered agents and distinct active agents per minute in the 24-hour production trace. (b) Cumulative distribution functions (CDFs) of the wait before a trigger-linked wake and the duration of the woken run. (c) Total process-tree resident set size (RSS, solid) and proportional set size (PSS, dashed) of 1, 16, and 128 waiting default Codex and Claude Code CLIs, showing medians across 15 trials with 128-CLI medians in the legend. (d) A bubblewrap-sandboxed Python script computes for a varying duration before hitting a missing command, module, or file: time to supply the missing resource (fix only) versus total recovery time (error exit, fix, and restarting the script from scratch). Points show medians across the three failure kinds with min--max whiskers.}
\label{fig:background}
\end{figure}

\para{Workload.} In persistent multi-agent deployments, teams of specialized agents, such as coordinators, coders, reviewers, and monitors, coexist long-term and collaborate asynchronously through events alongside direct user prompts. An agent sleeps until a relevant event arrives, such as a peer's message, a completed subtask, or a state change, then runs a turn and returns to waiting. Because agents remain registered across tasks and wait passively for events, most of them are idle at any given time (Figure~\ref{fig:background}a). In the referenced trace, at least 79\% of registered agents are idle in every minute. Their idle periods also span orders of magnitude (Figure~\ref{fig:background}b). Collaborating peers exchange bursts of messages seconds apart, yet may sit dormant for tens of hours or never wake again between tasks. Keeping a heavy process resident through long or indefinite dormancy wastes memory at scale, while cold-starting an agent on every wake penalizes rapid bursts. Collaboration dependencies are also uneven across the population. Only about a quarter of agents have downstream peers waiting on their output, whereas a small set of hub agents each have up to 26 dependents, so delaying one hub stalls all downstream work depending on it.

\para{Mismatch.} Conventional OSes force a trade-off between memory footprint and scheduling visibility. In default CLI deployments, designed for interactive sessions, each idle agent keeps an entire process tree resident while waiting for events or model replies (Figure~\ref{fig:background}c). A single waiting Codex or Claude Code process holds 114--174\,MB of resident set size (RSS) and 9--27 threads, so 128 waiting agents accumulate 14.5--19.6\,GB of total RSS and thousands of kernel threads. Even when shared read-only binaries and libraries are counted once via proportional set size (PSS), those 128 idle CLIs still occupy 2.7--10.6\,GB of physical memory.

Moving concurrency into a single user-space runtime, such as an actor framework or an \texttt{asyncio} event loop~\cite{seda-sosp01,capriccio-sosp03,orleans-socc11}, shrinks idle process memory but creates two new bottlenecks. First, inter-agent subscriptions and wait dependencies stay hidden inside user-space data structures, leaving the OS kernel to see only generic threads blocked on per-process \texttt{epoll}, \texttt{kqueue}, or \texttt{io\_uring} descriptors~\cite{kqueue-freenix01,iouring-2019}. Even pluggable Linux schedulers~\cite{ghost-sosp21,sched-ext-2024} operate at OS-thread granularity and cannot directly prioritize individual agents multiplexed inside one process. Second, every tool invocation launched by that user-space loop still crosses back into Linux to create a fresh process, build a sandbox namespace, and reclaim it upon exit, so OS-level process churn persists even when the harness itself is consolidated into one process (\S\ref{sec:eval-trace}).

\begin{figure*}[t]
\centering
\includegraphics[width=\textwidth]{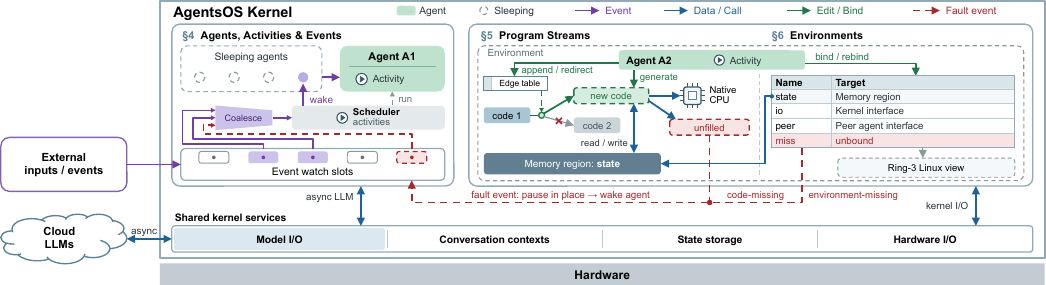}
\caption{\sys bare-metal kernel architecture. External inputs and events enter kernel event watch slots to wake sleeping agents, while an active agent runs a live program stream via its edge table and dynamic binding table inside an environment. Code-missing and environment-missing faults pause the activity in place and loop back via the event watch slots to wake an agent and resume execution. Cloud LLMs and hardware devices connect through shared kernel services below.}
\label{fig:arch}
\end{figure*}

\subsection{Runtime-Generated Workloads and Task Sandboxes}
\label{sec:bg-code}
\label{sec:bg-env}

\para{Workload.} Coding and productivity agents now write and run new code on the fly, not just call fixed tools~\cite{codeact-icml24,swe-agent-neurips24,openhands-iclr25}, and recent AI systems can already generate low-level code directly~\cite{alphadev-nature23,alphaevolve-arxiv25}. They also configure their workspace and build task-specific helpers as they go. Because each step depends on the output of earlier steps or of peers, both the code to execute and the resources it requires become known only while the task runs.

\para{Mismatch.} Conventional OSes treat a process as a container for a complete pre-built program, so agent harnesses by default spawn a fresh subprocess for each generated step. Each step pays three costs: process and namespace setup in the OS, language-runtime startup, and reloading state from disk after the previous subprocess exited. Across 20-step Python sessions on Linux, process and interpreter startup take 82--86\% of each step (versus $\sim$3\,ms of computation). Persistent runtimes~\cite{jupyter-elpub16,openhands-iclr25} eliminate per-step process startup by keeping an interpreter resident, yet they trade away memory density (inflating RSS across concurrent agents), remain bound to interpreted high-level execution, and can add code only after a script finishes, never while native code is running.

Existing sandboxes~\cite{firecracker-nsdi20,sock-atc18,catalyzer-asplos20,unikraft-eurosys21} fix a task's file view, mounted dependencies, and system-call interface before execution starts. When a generated script hits a missing command, module, or file mid-run, the OS returns an error and the script exits, discarding its in-memory state and requiring a full restart once fixed. In a bubblewrap sandbox (Figure~\ref{fig:background}d), supplying the missing resource takes $\sim$0.1\,ms, whereas total recovery time grows linearly with prior runtime, reaching 10.5\,s (over 100,000$\times$ the fix time). Across both agent concurrency and runtime-generated execution, harnesses emulate dynamic workloads atop OS abstractions built for static processes.

\section{\sys Overview}
\label{sec:overview}

\subsection{System Architecture}
\label{sec:arch}
\label{sec:objects}

\sys is a bare-metal operating system kernel whose central abstraction is the agent (Figure~\ref{fig:arch}). Computation follows one execution model in which an active agent runs an activity that executes a live program stream inside a runtime-composed environment. Figure~\ref{fig:arch} organizes this runtime into three core kernel subsystems: agents, activities, and events on the left (\S\ref{sec:agents}), and program streams (\S\ref{sec:streams}) alongside environments (\S\ref{sec:env}) on the right.

Beneath these three subsystems sit four shared kernel services. \emph{Model I/O} handles outbound TLS connections, connection pooling, prompt serialization, and streaming response parsing for remote language models. \emph{Conversation contexts} manage multi-turn histories as immutable content-addressed segments plus a mutable tail so forked agents share prefixes without copying. \emph{State storage} backs kernel objects and provides a swap tier over the local block device so dormant agent state moves out of RAM while compact identity and subscription metadata remain resident. \emph{Hardware I/O} drives multicore scheduling, timers, memory paging, and virtio network and block devices.

\begin{table}[t]
\centering
\footnotesize
\setlength{\tabcolsep}{3pt}
\begin{tabular}{@{}p{0.18\columnwidth}p{0.47\columnwidth}p{0.30\columnwidth}@{}}
\toprule
\textbf{Object} & \textbf{Role in \sys} & \textbf{Key kernel primitives} \\
\midrule
\raggedright Agent & \raggedright Long-lived principal that owns conversation context, an environment, and subscriptions & \raggedright create, fork, delete, sleep, wake \tabularnewline
\addlinespace[2pt]
\raggedright Activity & \raggedright Transient execution instance for an agent, spanning active computation and asynchronous waits & \raggedright start, wait, ready, cancel \tabularnewline
\addlinespace[2pt]
\raggedright Event & \raggedright Record of a state change that notifies subscribed agents & \raggedright publish, deliver \tabularnewline
\addlinespace[2pt]
\raggedright Subscription & \raggedright Kernel-wide rule specifying which events wake a target agent & \raggedright subscribe, match, coalesce \tabularnewline
\addlinespace[2pt]
\raggedright Program stream & \raggedright Long-running program whose code and control flow agents extend or revise while it runs & \raggedright append, replace, insert, redirect, trial \tabularnewline
\addlinespace[2pt]
\raggedright Environment & \raggedright Per-task mapping from names to memory regions and callable interfaces, extended at runtime & \raggedright bind, rebind, fork, save/restore, resolve miss \tabularnewline
\bottomrule
\end{tabular}
\caption{\sys core kernel objects, their roles, and key primitives. Appendix~\ref{app:primitives} lists the full registered interface catalog.}
\label{tab:objects}
\end{table}

To realize this execution model, the kernel exposes six core objects (Table~\ref{tab:objects}). Figure~\ref{fig:arch} from left to right shows how they operate together. Work begins when an external input or state change arrives as an \emph{event} and matches a subscription in the kernel's \emph{event watch slots}. After coalescing repeated events, the activity scheduler wakes the target sleeping agent and runs an activity for it, as shown on the left for \texttt{Agent~A1}. Once active inside a task's environment on the right, an agent such as \texttt{Agent~A2} executes a program stream whose fragments, such as \texttt{code~1} and \texttt{code~2}, are linked by a mutable table of control-flow edges called an \emph{edge table}. Updating that table lets the agent append or redirect execution to \texttt{new~code}, which runs natively on the CPU and continues directly on the \texttt{state} memory region left by earlier fragments.

What those fragments can read or invoke is governed by the environment's \emph{binding table} on the far right, which maps names such as \texttt{state}, \texttt{io}, and \texttt{peer} to memory regions and callable interfaces. If execution reaches an \texttt{unfilled} exit where the next code fragment has not been written yet, or references an \texttt{unbound} entry such as \texttt{miss}, the activity pauses in place with its state intact. The kernel sends a \fault{code-missing} or \fault{environment-missing} fault event back through the same event watch slots to wake the owning agent, which appends the missing fragment or binds the missing entry so execution resumes where it stopped. When the task finishes, the agent ends its activity and sleeps, while downstream agents bind the result region into their environments to read it without copying.

Putting all three abstractions in one kernel lets them reinforce one another. Decoupling agents from activities keeps idle agents off CPU cores and stacks, while subscriptions wake them on demand and expose wake dependencies. Execution faults reuse that same wake path so activities pause in place and resume once the missing code or binding arrives. Unifying memory regions and callable interfaces into one binding table makes cross-agent handoff zero-copy and lets cross-environment calls switch the active binding-table pointer without changing page tables. Table~\ref{tab:duality} compares \sys's core kernel primitives with the POSIX and Linux mechanisms they replace.

\begin{table}[t]
\centering
\scriptsize
\setlength{\tabcolsep}{3pt}
\begin{tabularx}{\columnwidth}{@{}>{\raggedright\arraybackslash}p{0.27\columnwidth}>{\raggedright\arraybackslash}p{0.31\columnwidth}>{\raggedright\arraybackslash}X@{}}
\toprule
\textbf{\sys primitive} & \textbf{OS counterpart} & \textbf{Agent-native role} \\
\midrule
\texttt{agent.fork} (\S\ref{sec:agent-fork}) & POSIX \texttt{fork()} + COW pages & Zero-copy prefix branching with shared LLM prompt-cache key \\
\addlinespace[1.5pt]
\texttt{wait\_any}, \texttt{cancel}, \texttt{release} (\S\ref{sec:identity}) & \texttt{epoll} + \texttt{waitpid} + \texttt{futex} + \texttt{kill} & Unified stackless wait over events, models, faults, and subtasks \\
\addlinespace[1.5pt]
\texttt{stream.observe*} (\S\ref{sec:edits}) & \texttt{ptrace} / eBPF \texttt{uprobes} & Zero-recompilation edge probes emitting subscription events \\
\addlinespace[1.5pt]
\texttt{stream.trial.*} (\S\ref{sec:edits}) & Copy-on-write trial runs & Test risky edits in a private COW copy before committing \\
\addlinespace[1.5pt]
\texttt{stream.repair*} (\S\ref{sec:edits}) & \texttt{SIGSEGV} / signal handlers & Pause on fault with registers and data intact, then resume \\
\addlinespace[1.5pt]
\texttt{env.save/restore}, \texttt{env.fork} (\S\ref{sec:envfault}) & Container layers / CRIU & Fast binding-table snapshots and COW branches \\
\addlinespace[1.5pt]
\texttt{env.bind(alias)}, \texttt{env.list} (\S\ref{sec:env-def}) & \texttt{SCM\_RIGHTS} + \texttt{mmap} + MCP & Zero-copy sharing and unified code/LLM tool discovery \\
\bottomrule
\end{tabularx}
\caption{Core \sys kernel primitives and the conventional OS or user-space mechanisms they replace.}
\label{tab:duality}
\end{table}

\subsection{Key Design Boundaries}
\label{sec:harness}
\label{sec:boundaries}

\para{Keeping routine kernel paths off model latency.}
Bringing harness mechanisms into the kernel does not put language-model inference on the kernel's fast path. Routine kernel operations such as event matching, activity dispatch, and binding lookup remain fixed kernel code. All model inference runs asynchronously inside agents through kernel model I/O (Figure~\ref{fig:arch}), covering ordinary agent turns as well as runtime hooks such as supplying missing code or bindings. A slow or failed model call therefore delays only the work that depends on it, because a waiting activity frees its CPU core right away so unrelated work continues.

\para{Consistent updates at fragment boundaries.}
Allowing agents to modify code and environments at runtime must not corrupt executing machine code or expose half-applied changes. \sys enforces one rule across both program streams and environments: an active fragment finishes under the machine code and bindings it started with, and concurrent edits take effect in arrival order between fragments, at the next fragment boundary (\S\ref{sec:edits}, \S\ref{sec:envfault}). Only filling a previously unbound entry applies right away, because no running code has resolved it yet and activities waiting on that entry can immediately retry.

\para{Privilege level and Linux compatibility.}
Core kernel code and translated stream fragments share a single privilege level and address space, so invoking a kernel interface or crossing into another environment avoids hardware privilege switches and page-table changes. Fragment checks, execution-bounds checks, and environment bindings confine each stream's memory and interface access in software. This paper focuses on the core kernel abstractions for agent execution, coordination, and runtime environments. Richer permission policies and multi-user access control are orthogonal and left to future work. In practice, agents also rely on existing Linux tools such as interpreters and compilers. Because these pre-compiled binaries are not written in the stream ISA, \sys runs them in ring~3 with hardware page tables and a file view derived from the same binding table (Figure~\ref{fig:arch}, \S\ref{sec:impl}, Appendix~\ref{app:internals}).

\section{Agents and Activities}
\label{sec:agents}

In current OSes, a process bundles an identity with executing threads and event wait sets, so a waiting agent CLI keeps a whole process in memory. For native execution, \sys replaces processes and threads with long-lived agents, transient activities, and kernel-wide subscriptions, so a sleeping agent holds no execution stack and an activity starts only when a subscribed event arrives.

\subsection{Separating Identity from Execution}
\label{sec:identity}

An agent is a long-lived principal that owns a conversation context, an environment controlling what its code can access, and subscriptions specifying which events wake it. An agent itself does not execute. When an event wakes it, the kernel creates a transient activity that runs a program stream, kernel code, or a Linux binary and suspends across asynchronous waits until the work completes.

\begin{figure}[t]
\centering
\includegraphics[width=\columnwidth]{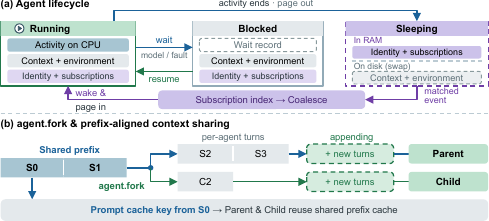}
\caption{Agent lifecycle and prefix-aligned context sharing. (a)~An activity releases its CPU core when blocked, and while an agent sleeps its context and environment page out to swap on disk, leaving only identity and subscriptions in RAM so matched events can wake it on demand. (b)~\texttt{agent.fork} shares existing context segments (\texttt{S0}--\texttt{S1}) by reference (copy-on-write), letting parent and child extend or edit their own branches independently while sharing the prompt cache key derived from \texttt{S0}.}
\label{fig:wakeup}
\end{figure}

CPU and memory follow this three-state lifecycle so idle agents stay cheap (Figure~\ref{fig:wakeup}a). \sys maintains a small pool of reusable execution stacks tied to the machine's CPU cores, avoiding a dedicated stack per agent or activity. While \emph{running}, an activity occupies a CPU core and borrows one stack from that pool. Once it \emph{blocks} on a model reply, timer, missing code, or missing binding, it returns both the core and the stack to the pool, leaving only a small wait record storing its resume position, saved registers, and wait condition (Appendix~\ref{app:primitives} lists all ten wait conditions). Once its activity ends and the agent returns to \emph{sleeping}, state storage can swap least-recently-used idle context and environment state to the local block device and free that RAM. Only compact agent identity metadata and subscription entries remain resident, so unrelated events never bring a sleeping agent back into memory. When a subscribed event wakes the agent, the kernel reloads that state from swap before starting an activity.

\para{Unified waits, group join, and cascading cancellation.}
On Linux, waiting for signals, timers, child exits (\texttt{waitpid}), file descriptors (\texttt{epoll}), and locks (\texttt{futex}) uses separate interfaces, and orphaned subprocesses can linger as zombies. \sys handles all ten blocking causes through one wait mechanism and compact stackless resume records (Table~\ref{tab:app-activity} in Appendix~\ref{app:primitives}), covering events, child activities, region leases, model replies, timers, peer calls, unfilled code edges, unbound names, and stream faults. Two primitives build on this unified wait path. First, \texttt{wait\_any} works like \texttt{select} and \texttt{waitpid(-1)}: a coordinator waits on a group of child activities and resumes as soon as any one finishes, breaking ties in input order, while \texttt{set\_wait\_deadline} adds a timeout to any wait. Second, \texttt{cancel} stops an activity and all of its descendants together, and \texttt{release} reclaims their records once the whole subtree finishes, avoiding zombie tasks.

\subsection{Event Subscriptions}
\label{sec:subscriptions}

State changes enter the kernel as structured events, covering external inputs, model replies, object updates, execution faults, and driver interrupts. Each event carries a kind string, a source or target object, and optional key-value attributes. A subscription tells the kernel which events should wake a target agent by matching those fields. For example, a downstream peer can subscribe to \texttt{activity.finished} events from \texttt{A1} so the kernel wakes it as soon as \texttt{A1} completes a turn. Likewise, two agents can watch \texttt{disk.usage} events on the same volume, with a cleanup agent matching \texttt{level=80\%} and an alert agent matching \texttt{level=90\%}. When structured fields alone cannot express relevance, a subscription can attach an optional \emph{natural-language filter}, a plain-text condition such as ``affects my code?'' on \texttt{docs/**}, evaluated by the system's \emph{matcher agent}. Any matching event is appended to the target agent's \emph{inbox}, a per-agent kernel queue of pending events, and wakes the agent if it is asleep.

\para{Programmable two-stage index.}
Unlike interrupts or POSIX signals tied to fixed OS codes, event kinds and subscriptions are open and programmable, allowing drivers, services, and agents to define new kinds and update their subscriptions at runtime. The kernel organizes all event watch slots (Figure~\ref{fig:arch}) into one kernel-wide \emph{subscription index} keyed by kind, target scope, and attributes, so subscriptions stay active even while agents are swapped out. Matching runs in two stages to keep the kernel fast path off model latency. First, the kernel looks up structured fields in RAM in sub-microsecond hot paths and delivers structured-only matches straight to their inboxes with no model call. Second, subscriptions that also carry a natural-language filter are passed asynchronously to the matcher agent, a system agent that checks all natural-language filters for an event in one batched model call. Because this check runs off the fast path, a slow or unreachable matcher never stalls structured subscriptions. If the matcher times out or fails, the kernel delivers the candidate event anyway so nothing is silently lost.

\para{Coalescing and backpressure.}
Each agent runs one turn at a time and drains its inbox when the next turn starts. If a source emits many updates before the subscriber handles them, delivering each one separately would trigger redundant wake-ups and model turns. \sys therefore \emph{coalesces} pending updates of the same coalescible event kind from the same source into a single inbox entry so the subscriber wakes once and sees the latest state, while non-coalescible events queue intact. Each inbox has a fixed capacity so a fast sender waits when an inbox is full without dropping events, and if two agents wait on each other's full inboxes, the kernel temporarily admits an event past the limit to avoid deadlock.

\para{Subscription graph.}
\label{sec:subgraph}
In multi-agent workflows, some agents sit on the critical path, such as a coordinator or shared analysis agent with dozens of workers waiting on its output or leading a multi-stage pipeline (\S\ref{sec:bg-agents}). Current OS schedulers see only threads and cannot tell which agents unblock others. Because \sys keeps all subscriptions inside the kernel, the subscription index already reveals whose output wakes whom. The kernel maintains a \emph{subscription graph} with a directed edge from agent $B$ to agent $A$ whenever $A$ subscribes to $B$'s output or awaits the reply to a call to $B$. From this graph, the kernel tracks two lightweight priority metrics per agent: how many downstream peers watch it, and its chain depth, the longest acyclic chain of dependents behind it. Priority promotion triggers only when ready activities outnumber idle CPU cores, incurring zero ranking scans on an uncongested system. Under congestion, the scheduler reorders the per-CPU ready queue by subscriber count first so the agent that unblocks the most peers runs earliest, breaks ties by deeper chain depth to keep long pipelines moving, and falls back to first-come, first-served order.

\subsection{Agent Fork, Context Sharing, and Model I/O}
\label{sec:agent-fork}

An agent often needs to branch parallel workers from its current conversation, for example to investigate separate bug hypotheses or patch different modules after reading a codebase. \sys provides \texttt{agent.fork}, analogous to POSIX \texttt{fork}. The child receives a new identity and a forked environment (\S\ref{sec:envfault}), yet does not inherit the parent's subscriptions so events meant for the parent do not also wake the child.

To make branching cheap in both local memory and remote LLM inference, \sys stores each conversation context as a list of immutable \emph{sealed} segments for completed turns (each addressed by its content hash) plus one mutable \emph{open} tail for the active turn (Figure~\ref{fig:wakeup}b). Calling \texttt{agent.fork} or \texttt{context.fork} copies only this short list of hashes, reading or copying no prompt text. Parent and child share all existing sealed segments (\texttt{S0} and \texttt{S1}) by reference while appending or editing their own branches (\texttt{S2}--\texttt{S3} and \texttt{C2}) independently. Each forked agent owns references to its context and environment, so \texttt{agent.delete} frees any unshared state automatically.

Because model I/O also runs inside the kernel, it uses this segment layout directly (Appendix~\ref{app:internals}). First, it caches the encoded JSON for each sealed segment and tool list by hash, avoiding repeated encoding when many forked agents send the same history prefix. Second, it sets an OpenAI-compatible \texttt{prompt\_cache\_key} from the model name and the first sealed segment (\texttt{S0}), so forked siblings hit the same remote prompt cache. Third, when a long conversation hits its token limit, trimming drops older turns \emph{after} the shared prefix first while keeping user messages and segments holding live object references intact. All outbound calls share pooled keep-alive TLS connections so short turns avoid repeated handshakes.

\section{Program Streams}
\label{sec:streams}

When an agent tackles a multi-step task on Linux, it typically works in a tool-calling loop, writing short scripts and running them through a shell or an interpreter such as Python. By default, each tool call spawns a subprocess and reloads prior results from disk. Even resident interpreters still execute agent code through a high-level language runtime and usually add code only between completed script invocations. Yet AI systems are increasingly able to generate low-level code directly, from assembly-level algorithms in AlphaDev~\cite{alphadev-nature23} to LLM-evolved kernels in AlphaEvolve~\cite{alphaevolve-arxiv25}. \sys builds on this shift with program streams, a native execution model in which agents emit short assembly-level fragments that the kernel translates directly into x86-64 machine code. Bypassing interpreters, optimizing compilers, subprocess startup, and user/kernel crossings cuts execution and installation overhead once code is emitted, while keeping working state in memory and letting agents append, redirect, or replace upcoming code mid-run (Figure~\ref{fig:stream-loop}).

\subsection{The Stream Model}
\label{sec:stream-model}

\begin{figure}[t]
\centering
\includegraphics[width=\columnwidth]{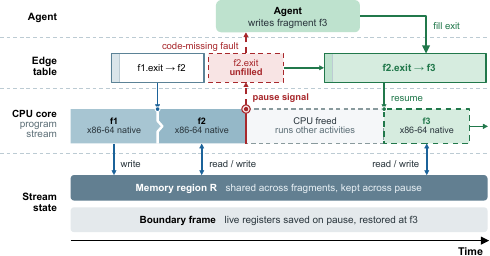}
\caption{A program stream over time. Native fragment \texttt{f1} jumps directly to \texttt{f2} through the edge table without waking the agent. At the unfilled exit after \texttt{f2}, the activity pauses and frees its core while keeping memory region~\texttt{R} and the boundary frame. A code-missing fault wakes the agent to write \texttt{f3} and fill \texttt{f2.exit}, resuming execution in place at \texttt{f3}.}
\label{fig:stream-loop}
\end{figure}

A program stream consists of executable \emph{fragments} and a mutable edge table. Each fragment is a short instruction sequence with one entry, one or more \emph{exits}, and optional internal loops for compute-heavy work, while the edge table maps each exit to a target fragment, an \texttt{unfilled} slot, or the end of the stream. Fragments can also invoke sub-streams through \texttt{call.edge}, pushing a continuation exit onto an activity-private call stack bounded to 64 frames, and return via \texttt{ret}. When execution reaches an exit, called a \emph{fragment boundary}, it reads that edge-table entry and jumps to its target. In Figure~\ref{fig:stream-loop}, fragment \texttt{f1} runs natively on x86-64, follows \texttt{f1.exit} in the edge table, and jumps directly to \texttt{f2} while the owning agent remains asleep. Because agents submit fragments independently of execution, they can also fill upcoming exits ahead of time so code generation overlaps with CPU work.

Data and execution state live outside individual fragments. Shared data resides in the memory \emph{regions} bound in the stream's environment, the only memory a fragment can access. In Figure~\ref{fig:stream-loop}, \texttt{f1} writes into region \texttt{R} and \texttt{f2} updates it directly. Newly added code such as \texttt{f3} can therefore operate straight on the working state earlier fragments left behind, without spawning a new process or reloading files between steps. Alongside those regions, the running activity tracks its execution position and its \emph{boundary frame}, a compact 192-byte register snapshot holding the eight 64-bit general-purpose registers (\texttt{r8}--\texttt{r15}) and eight 128-bit vector registers (\texttt{xmm0}--\texttt{xmm7}) carried from one fragment to the next, keeping both intact whenever the stream pauses.

\subsection{Live Stream Edits and Fault Repair}
\label{sec:codemissing}
\label{sec:edits}

\begin{figure}[t]
\centering
\includegraphics[width=\columnwidth]{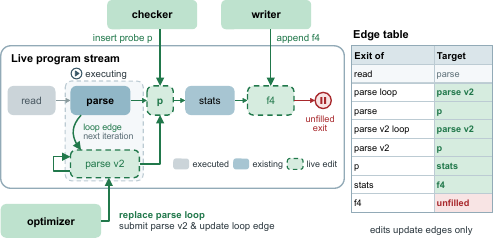}
\caption{Concurrent live edits: a writer appends \texttt{f4}, a checker inserts a probe fragment \texttt{p}, and an optimizer replaces the hot \texttt{parse} loop with \texttt{parse v2}. Each edit changes only edge-table entries and takes effect at the next fragment boundary.}
\label{fig:live-edit}
\end{figure}

While a stream runs, agents can append, insert, replace, redirect, or disconnect edges through \texttt{stream.edit}. Every fragment is \emph{immutable} once translated into machine code and addressed by the SHA-256 hash of its UTF-8 source, so edits never overwrite active or completed code. They update only the edge table and take effect in arrival order at the next fragment boundary. In Figure~\ref{fig:live-edit}, fragment \texttt{read} has finished and \texttt{parse} is executing a hot loop ahead of \texttt{stats}. While \texttt{parse} runs, three agents edit the stream concurrently: a \texttt{writer} appends \texttt{f4} after \texttt{stats}, a \texttt{checker} inserts a probe \texttt{p} between \texttt{parse} and \texttt{stats}, and an \texttt{optimizer} submits a faster \texttt{parse v2} and redirects the loop back-edge to it. Because \texttt{parse} loops through an edge-table back-edge, not an internal jump, the current iteration finishes under its original machine code, the next enters \texttt{parse v2}, and execution flows through \texttt{p}, \texttt{stats}, and \texttt{f4} when the loop exits.

\para{Live edge observation.}
Inspecting a running program on Linux usually requires stopping threads with \texttt{ptrace} to copy memory out, or compiling and attaching eBPF \texttt{uprobes}. Because stream control already passes through the edge table, \sys offers built-in probes via \texttt{stream.observe} and \texttt{stream.observe.region}. An agent can attach a probe to any fragment exit to record chosen registers or region bytes, and remove it with \texttt{stream.unobserve}. Each time execution crosses that exit, the kernel emits a \texttt{stream.observation} event into the subscription index without pausing or recompiling the stream, so monitor, debugger, or optimizer agents wake up through the usual event path.

\para{Isolated trial forks.}
Before committing a risky rewrite such as \texttt{parse v2}, an agent can test it on a private copy of the running stream with \texttt{stream.trial.fork}. At a fragment boundary, the kernel clones the edge table, forks the environment in copy-on-write mode (\S\ref{sec:envfault}), and starts a trial activity with the same saved registers. Any memory writes in the trial go to private copies and never touch the main stream. After checking the result, the agent calls \texttt{stream.trial.commit} to apply the tested edge edits atomically to the main stream (aborting if another edit changed the edges in the meantime), or \texttt{stream.trial.discard} to drop the trial.

\para{Code-missing and runtime faults.}
If execution catches up to an \texttt{unfilled} exit before any agent has supplied the next fragment, the stream does not terminate. In Figure~\ref{fig:stream-loop}, when \texttt{f2} hits that exit, the activity pauses and frees its CPU core for other activities while keeping region \texttt{R} and the boundary frame intact. The kernel delivers a \fault{code-missing fault} naming the fragment, exit, and boundary frame to the agents subscribed to the stream. Just as a page fault pauses execution until the kernel loads missing memory, a code-missing fault pauses the stream until an agent supplies missing code. The woken agent submits \texttt{f3} to fill \texttt{f2.exit}, and the kernel validates it, translates it into native x86-64, and resumes execution in place with the saved registers restored.

Runtime faults, such as out-of-bounds region accesses, integer divide-by-zero, misaligned 64-bit atomics, and call-stack overflow, follow the same pause-and-wake path. Unlike POSIX \texttt{SIGSEGV} or \texttt{SIGFPE}, which kill a process or jump into a limited signal handler, a stream fault simply pauses the activity before the bad instruction writes anything, leaving all earlier work intact. Using \texttt{stream.describe}, \texttt{stream.frame.read/write}, and \texttt{stream.region.read/write}, the woken agent inspects the saved 192-byte register frame and memory regions, fixes the state, and either retries the same instruction (\texttt{stream.repair}) or jumps into a fixed replacement fragment (\texttt{stream.repair.at}) without restarting the stream.

\subsection{Stream ISA and Copy-and-Patch Translation}
\label{sec:isa}

To run agent-generated code natively on standard x86-64 CPUs while keeping kernel execution safe, \sys defines a \emph{stream ISA} built directly on x86-64 assembly (Appendix~\ref{app:isa} provides the complete instruction catalog and ABI). Ordinary register computation, SSE2 scalar and 128-bit vector operations, sequentially consistent 64-bit atomics, and local branches carry over one-to-one, so models emit familiar assembly text and the kernel checks and assembles it straight into native machine code. To support the stream execution model inside the kernel, the ISA alters this base in two ways. First, control flow allows only direct local branches inside a fragment and explicit \texttt{exit}, \texttt{call.edge}, or \texttt{ret} instructions routed through the edge table, forbidding raw indirect jumps, stack-based returns, and jumps outside a fragment. Second, raw memory addresses, privileged instructions, and direct writes to the stack pointer (\texttt{rsp}) or system registers are omitted, leaving the stack and system state to the kernel. A fragment therefore reaches beyond its 16 boundary-frame registers through only two environment-resolved forms: \texttt{[region + offset]} for memory access and \texttt{call interface} for external operations.

\begin{figure}[t]
\begin{lstlisting}[language={}]
.entry stats
.interface aggregate (u64) -> (u64)
.exit next
stats:
    mov r8, 0
    mov r9, 0
loop:
    mov r10, [samples + r9]   # SFI bounds-checked load
    add r8, r10
    add r9, 8
    cmp r9, 64
    jb loop                   # back-edge preemption check
    call aggregate (r8) -> (r11)
    mov [result + 0], r11     # static bounds check if bound
    exit next                 # jump through edge table
\end{lstlisting}
\caption{A concrete stream-ISA fragment summing eight 64-bit words from \texttt{samples}, calling the bound or open \texttt{aggregate} interface, writing \texttt{result}, and transferring through \texttt{next}.}
\label{fig:isa-example}
\end{figure}

Figure~\ref{fig:isa-example} shows a complete stream-ISA fragment. Declarations at the top name the entry label, required interface signatures, and edge-table exits. Inside the body, \texttt{mov r10, [samples + r9]} accesses memory by symbolic region name plus register offset, \texttt{jb loop} forms an internal backward branch, and \texttt{call aggregate (r8) -> (r11)} invokes an environment-resolved interface with explicit argument and result registers.

Installing a submitted fragment takes a single linear verification and translation pass that completes in microseconds (\S\ref{sec:eval-mech}). Walking the fragment once, the verifier checks every instruction (including unreachable instructions) for valid opcodes, register classes, and immediate bounds. It checks that every branch target resolves inside the fragment, that every conditional branch immediately follows a \texttt{cmp} or \texttt{test} with no intervening label so condition flags are always defined, and that the final instruction transfers control explicitly with no fallthrough. It resolves every referenced region and interface against the environment, rejecting type or signature mismatches while registering missing names as open entries.

For each verified instruction, the translator emits native machine code by copying a prebuilt x86-64 opcode stencil and patching its register fields and immediates, as in copy-and-patch compilation~\cite{copy-and-patch-oopsla21}. Two inline guards keep emitted code safe and preemptible at kernel privilege. First, for constant memory offsets such as \texttt{[result + 0]}, the verifier proves bounds statically whenever the region is already bound and caches the verified sub-range in a per-activity view descriptor. For dynamic offsets such as \texttt{[samples + r9]}, the translator emits software fault isolation bounds checks~\cite{sfi-sosp93} verifying unsigned \texttt{length >= width} and \texttt{offset <= length - width} (plus 8-byte alignment for atomics) before forming any address. Second, on every backward branch whose target instruction index is less than or equal to its own index, the translator inserts a lightweight \emph{preemption checkpoint} that polls a kernel yield flag passed in \texttt{RDX}. When set, the fragment saves its 16-register frame and yields the CPU, allowing the scheduler to preempt long loops without waiting for a fragment exit. Because emitted stencils embed no environment IDs, raw object addresses, or edge targets, the translated W\^{}X machine code is keyed solely by fragment hash and reused across environments.

\subsection{Vision: From Static Applications to an Alive, Evolving System}
\label{sec:stream-vision}

\begin{figure*}[t]
\centering
\includegraphics[width=\textwidth]{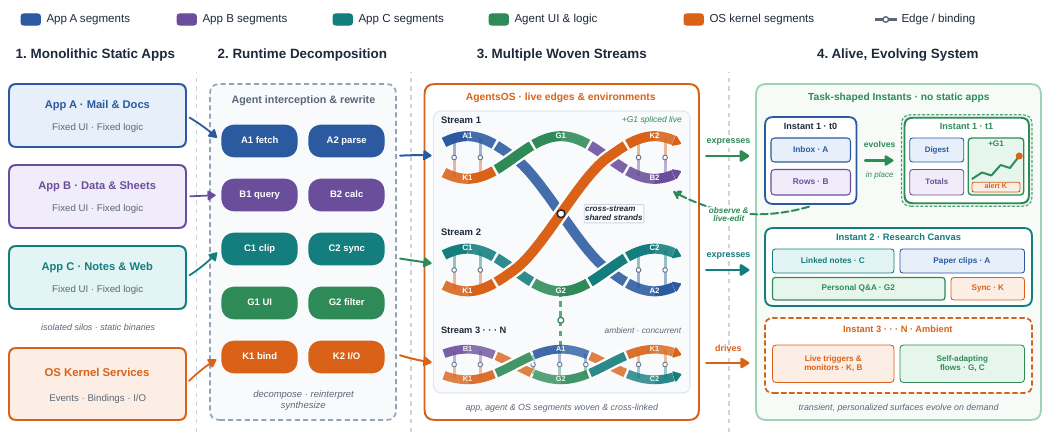}
\caption{Future direction enabled by live program streams. Agents intercept and decompose monolithic static applications into reusable code segments (Stages~1 and~2), weave application, agent, and OS kernel segments into multiple concurrent, cross-linked program streams inside \sys (Stage~3), and express an alive, evolving system made of \emph{Instants} (Stage~4). An \emph{Instant} is a transient, task-shaped user surface assembled on demand from live streams. Unlike a static application, an Instant evolves in place as agents observe user activity and splice new fragments into its backing stream, shares live state across cross-linked streams, and dissolves when the task ends.}
\label{fig:dna-streams}
\end{figure*}

Looking beyond today's agent tool calls, live program streams and on-demand environments point toward a different way to organize software, where the fixed boundary of the \emph{application} dissolves into an alive, evolving system (Figure~\ref{fig:dna-streams}). Today's systems package features into separate, pre-built applications such as mail clients, spreadsheets, note tools, and browsers whose layouts and boundaries are fixed by their vendors. Users have to fit their work around those silos, switching between windows and copying data across programs.

Because \sys lets agents inspect live state at fragment boundaries (\texttt{stream.observe*}), swap or splice code through the edge table (\texttt{stream.edit}), and bind memory and interfaces at runtime (\texttt{env.bind}), agents at the OS or intermediate runtime layer can treat software as live parts that are continually taken apart and rebuilt. First, an agent \emph{decomposes} monolithic applications into small reusable code segments (such as fetchers, query engines, calculators, and views) alongside OS kernel segments for events, bindings, and I/O. Second, it \emph{intercepts and rewrites} those segments on the fly, reshaping layouts, dropping unused panels, adding personal filters, or converting data formats directly in memory without waiting for a vendor release. Third, \sys weaves application, agent, and OS segments into \emph{multiple concurrent streams} that cross-link and share live strands inside the kernel, reusing common logic and live state across tasks through shared edge tables and environment bindings.

In this model, the user-facing layer no longer consists of installed applications. Each running stream expresses an \emph{Instant}, meaning a transient, task-shaped surface materialized on demand for the work happening at that moment. An Instant pulls together only the views, logic, and kernel bindings needed for one goal, such as an inbox digest coupled with live spreadsheet totals or a research canvas linking notes, paper clips, and personal Q\&A. Because agents continuously observe user actions and edit the backing stream through live edge updates, an Instant evolves in place while it is being used (for example, shifting from \texttt{Instant~1} at $t_0$ to $t_1$ as a newly spliced fragment adds a trend chart and a kernel alert). Cross-linked streams allow live state and segments to flow across concurrent Instants, ambient background Instants keep monitoring triggers and adapting workflows without a foreground window, and foreground Instants dissolve once a task finishes.

Our current prototype implements the kernel mechanisms behind this vision (verified fragment translation, live edge edits, boundary probes, copy-on-write trials, and dynamic bindings) for stream-ISA code. Extending it across existing software ecosystems remains open work. Doing so will require decomposing legacy binaries or bytecode into small reusable segments, re-verifying rewritten code incrementally, and tracking ownership and trust boundaries across third-party fragments.

\section{Environments as On-Demand Kernels}
\label{sec:env}

A program stream specifies which fragment runs next, yet each fragment refers to memory and external operations only by name, such as \texttt{samples} in \texttt{[samples + r9]} or \texttt{aggregate} in \texttt{call aggregate}. To access that memory or invoke that operation, each name must be bound to an actual memory area or callable implementation. Conventional OSes split these bindings across specialized subsystems, from page tables and file descriptors to mount namespaces and system-call tables (Table~\ref{tab:env}). Together, these bindings define the exact memory, files, devices, and system services that running code can reach. Because each conventional subsystem is tuned for pre-built software, it either returns an error or applies a fixed kernel or linker rule whenever code requests a missing file, memory page, or service. For agent-driven tasks whose code and dependencies evolve during execution, \sys exposes those bindings through one runtime-composed environment, a task-specific kernel that grows on demand while code runs.

\subsection{Unified Binding Table}
\label{sec:env-def}

\providecommand{\envcell}{\raggedright\let\\\tabularnewline}
\begin{table}[t]
\centering
\footnotesize
\setlength{\tabcolsep}{3pt}
\begin{tabular}{@{}p{0.215\columnwidth}p{0.24\columnwidth}p{0.225\columnwidth}p{0.245\columnwidth}@{}}
\toprule
\envcell \textbf{Mechanism} & \envcell \textbf{Binds} & \envcell \textbf{On a miss} & \envcell \textbf{When updated} \\
\midrule
\envcell Page table & \envcell page $\to$ frame & \envcell kernel page fault & \envcell after TLB flush \\
\envcell fd table & \envcell integer $\to$ file & \envcell returns \texttt{EBADF} & \envcell at \texttt{open}, \texttt{dup2} \\
\envcell Mount namespace & \envcell path prefix $\to$ fs & \envcell returns \texttt{ENOENT} & \envcell at mount \\
\envcell Syscall table & \envcell number $\to$ service & \envcell returns \texttt{ENOSYS} & \envcell at kernel build \\
\envcell Dynamic linking & \envcell symbol $\to$ code & \envcell fixed search or error & \envcell at load or first call \\
\envcell Devices & \envcell port $\to$ hardware & \envcell driver probe & \envcell at hot-plug \\
\midrule
\envcell \sys environment & \envcell name $\to$ region or interface & \envcell agent at runtime & \envcell bind: immediately; rebind: next fragment \\
\bottomrule
\end{tabular}
\caption{Binding mechanisms in conventional OSes compared with an \sys environment.}
\label{tab:env}
\end{table}

In \sys, a task reaches all of the resources and services behind Table~\ref{tab:env} by reading or writing data or by invoking an operation. Its environment is a single binding table whose entries, called \emph{bindings}, each pair a name written in code with either a region or an interface (Figure~\ref{fig:envfault}). A \emph{region} is a readable and writable memory area backed by a kernel object with a base address and length, akin to a Multics segment~\cite{multics-cacm68}. Regions hold both in-memory buffers and file data, and entries declared with an absolute path also appear directly in a Linux tool's file view. An \emph{interface} is a named operation carrying a typed signature and a short text description. System calls, library calls, IPC, device I/O, and peer requests all use the same \texttt{call interface} instruction, and the binding decides what runs.

\para{Interfaces created at runtime and unified tool discovery.}
An interface binding can point to a built-in kernel service such as \texttt{clock.now}, another program stream such as \texttt{aggregate} or \texttt{plot} (Figure~\ref{fig:envfault}), a device driver, a peer agent, or an \texttt{alias} pointing to a binding in another environment. Calling a peer-agent interface sends a request event and pauses the caller until the peer sends back typed return values via \texttt{stream.reply} or \texttt{stream.reply.values}.

Agents add new task-specific interfaces on the fly with \texttt{env.declare} and \texttt{env.bind}, and inspect an environment with \texttt{env.list} and \texttt{env.resolve}. Every bound interface works for both running code and the language model. Native fragments call it directly with \texttt{call interface}, checked statically against its signature. When an agent queries its language model, kernel model I/O reads the same binding table and turns each bound interface's parameter names, types, and descriptions into JSON tool definitions automatically. Conventional stacks split this across an OS syscall table for code and a user-space tool protocol such as the Model Context Protocol (MCP)~\cite{mcp-2024} for models. In \sys, one binding table serves both.

\para{Scoped delegation, aliasing, and revocation.}
Because all memory accesses, interface calls, and model tool calls go through the binding table, \emph{an agent and its code can touch only what their environment exposes}. In conventional OSes, sharing a resource across isolated tasks requires passing file descriptors over Unix sockets (\texttt{SCM\_RIGHTS}), setting up shared \texttt{mmap} regions, and separately registering tool metadata in user space. In \sys, \texttt{env.bind} with an \texttt{alias} target (or a fixed byte slice \texttt{(object, offset, length)}) shares a single region or interface from one environment into another without copying data or exposing anything else, while \texttt{env.unbind} revokes access at the next fragment boundary. In Figure~\ref{fig:envfault} (bottom), \texttt{analyst} writes its output into region \texttt{R}, and binding \texttt{R} as \texttt{input} in \texttt{reporter}'s environment lets \texttt{reporter} read that memory directly without seeing \texttt{analyst}'s raw \texttt{samples} region.

\subsection{On-Demand Evolution}
\label{sec:envfault}

\begin{figure}[t]
\centering
\includegraphics[width=\columnwidth]{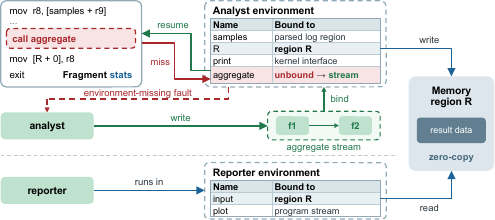}
\caption{Top: calling the unbound \texttt{aggregate} interface raises an environment-missing fault to \texttt{analyst}, which writes and binds an \texttt{aggregate} stream so the paused call resumes in place. Bottom: \texttt{reporter} reads result region~\texttt{R} directly through its own binding table without copying data or accessing \texttt{samples}.}
\label{fig:envfault}
\end{figure}

Because missing files or tools fail with errors in conventional sandboxes, tasks often pre-expose broad directories and permissions up front. In \sys, an environment can start nearly empty, with the kernel recording any missing name in a submitted fragment as an \emph{unbound entry} and deferring binding until execution reaches that name. In Figure~\ref{fig:envfault} (top), fragment \texttt{stats} reads \texttt{samples} and reaches \texttt{call aggregate}, which is unbound in the \texttt{analyst} environment. The activity pauses with its registers and regions intact, and the kernel delivers an \fault{environment-missing fault} to the environment's subscribers (by default its creator) with the missing name, target kind (region or interface), and call arguments. Unlike page faults or dynamic linkers that follow fixed rules (Table~\ref{tab:env}), the woken \texttt{analyst} agent decides how to respond: bind an existing region or interface, allocate a new region (\texttt{new\_region}), write a stream (\texttt{f1} and \texttt{f2}) implementing \texttt{aggregate}, or deny the request. Once \texttt{aggregate} is bound, \texttt{call aggregate} retries in place and \texttt{stats} writes the result to region \texttt{R} without recomputing earlier work. While filling an unbound entry applies immediately, changing or removing an active binding follows the fragment-boundary rule of live stream edits (\S\ref{sec:edits}), so each activity sees the update only at its next boundary and every fragment finishes under its original bindings.

\para{Environment fork and lightweight snapshots.}
Because an environment is just a small binding table, \sys can branch and snapshot it directly without copying filesystem images or restarting processes, playing the role of container layers and CRIU checkpoints on Linux. Calling \texttt{env.fork} copies active bindings into a new child environment in either \emph{shared} or \emph{trial} mode. In \texttt{shared} mode, parent and child point to the same underlying memory regions while adding or removing bindings independently, which fits collaborating peers created by \texttt{agent.fork}. In \texttt{trial} mode, writes in the child go to private copy-on-write copies so test runs never touch the parent's data. To reuse a configured workspace and toolset across tasks, \texttt{env.save} records a lightweight snapshot of the table and returns a handle. Later, \texttt{env.restore} builds a fresh environment from that handle in microseconds, and \texttt{env.release\_save} lets the kernel reclaim the snapshot once it is no longer needed.

\subsection{Execution Domains}
\label{sec:domains}

To enforce the same environment boundaries on both native program streams and existing Linux tools, \sys projects one binding table onto two execution domains. For native program streams, the kernel replaces each symbolic name with a stable slot index when installing a fragment, and before entering native code builds a small descriptor array holding each region's base address and byte length (Appendix~\ref{app:isa}). When a stream calls an interface backed by another stream, such as \texttt{stats} calling \texttt{aggregate}, the callee runs in its own environment: the kernel switches to the callee's binding-table pointer on entry and restores the caller's on return, crossing boundaries without a page-table switch or TLB flush.

For an existing Linux binary such as Python, \texttt{jq}, or \texttt{grep}, the minimal ring-3 Linux compatibility domain (\S\ref{sec:impl}, Appendix~\ref{app:internals}) generates hardware page tables and a path-indexed file view directly from the same binding table. Path-annotated regions appear as ordinary files, ELF binaries and dynamic linkers load lazily from bound file objects, and every Linux process executes as an activity tracked in the kernel wait graph. Accessing an unbound path, missing command, or missing module in that view suspends the Linux activity and raises the exact same \fault{environment-missing fault} as an unbound stream call, allowing the owning agent to supply the missing resource and resume execution in place.

\section{Implementation}
\label{sec:impl}

\begin{table}[t]
\centering
\footnotesize
\setlength{\tabcolsep}{3pt}
\begin{tabular}{@{}lr@{\hspace{8pt}}lr@{}}
\toprule
\textbf{Component} & \textbf{KLoC} & \textbf{Component} & \textbf{KLoC} \\
\midrule
Base (boot, SMP, paging) & 17.7 & Program streams & 22.0 \\
Agent \& harness runtime & 20.5 & Ring-3 Linux domain & 19.2 \\
System agents & 15.8 & Environments \& tables & 12.4 \\
Object store \& objects & 11.4 & Drivers, TCP/IP, TLS & 10.6 \\
Activities \& dispatch & 9.8 & Interface crates & 9.1 \\
Contexts \& Model I/O & 8.8 & Web gateway \& metrics & 8.0 \\
Events \& subscriptions & 7.6 & & \\
\midrule
Core kernel total & 173.0 & Tests \& scenarios & 9.0 \\
\bottomrule
\end{tabular}
\caption{Size of \sys components in thousands of non-blank, non-comment lines of Rust (excluding tests and scenario harnesses. Rounded component rows sum to 172.9K vs.\ the exact 173.0K total).}
\label{tab:impl}
\end{table}

\sys is implemented from scratch in 173K lines of Rust (Table~\ref{tab:impl}), plus 9.0K lines of guest probes, interface acceptance tests, and benchmark scenario harnesses. External dependencies are limited to OS-independent (\texttt{no\_std}) crates for TCP/IP (\texttt{smoltcp}), TLS (\texttt{rustls}), cryptography, and JSON serialization. The kernel boots on multicore x86-64 hardware under QEMU/KVM via UEFI, initializes symmetric multiprocessing (SMP) cores and APIC timers, and drives virtio-net and virtio-blk devices. We developed \sys with the assistance of coding agents, facilitated by the auto-research platform The Fourth Institute\footnote{\url{https://github.com/EatonZhou/the-fourth-institute}}.

\para{Memory safety and \texttt{unsafe} confinement.}
Every subsystem, runtime crate, system agent, and interface outside the hardware base compiles with \texttt{\#![forbid(unsafe\_code)]}. All \texttt{unsafe} Rust sits inside the 17.7K-line base layer covering UEFI boot, interrupts, x86-64 paging, execution-stack switching, and W\^{}X transitions for translated fragments. Subsystems connect through typed Rust trait crates (9.1K LoC) wired at boot, so the same code runs both on bare metal and in host unit tests.

\para{State storage and swap tier.}
Kernel objects (agents, contexts, environments, regions, and compiled fragment metadata) live in a content-addressed object store (11.4K LoC). Sealed context segments and immutable fragment sources are stored by SHA-256 content hash so forked agents and repeated submissions deduplicate automatically. Under memory pressure, the store swaps out least-recently-used sleeping contexts and idle environment state to the virtio-blk disk, keeping only compact agent identities and active subscriptions in RAM.

\para{Kernel Model I/O and web gateway.}
Model I/O (5.7K LoC, alongside 3.1K LoC of context management) implements an OpenAI-compatible streaming chat client directly inside the kernel over \texttt{smoltcp} and \texttt{rustls}. It pools keep-alive TLS connections across agents, caches encoded JSON for sealed context segments and tool lists, and sets a SHA-256 \texttt{prompt\_cache\_key} header from the first sealed segment. Responses are parsed incrementally as Server-Sent Events (SSE), so waiting activities release their CPU core between incoming chunks. A built-in web gateway (6.1K LoC) exposes task submission, streaming observations, and diagnostic inspection over HTTP without requiring an external host daemon.

\para{System agents and generic loop.}
Program-driven system agents (15.8K LoC) run inside the same activity framework as user agents, including the \emph{matcher}, \emph{scheduler}, and \emph{organizer} agents. Model-driven agents share one generic main loop in the runtime (20.5K LoC) that drains an agent's inbox, queries model I/O with bound interfaces as tools, dispatches calls or stream submissions, and sleeps when idle.

\para{Minimal ring-3 Linux compatibility domain.}
To run unmodified Linux tools such as Python, shells, compilers, and \texttt{jq}, \sys includes a ring-3 Linux compatibility layer (19.2K LoC, Appendix~\ref{app:internals}). The domain parses static and dynamically linked x86-64 ELF binaries (including \texttt{PT\_INTERP} dynamic loaders), maps segments lazily into ring-3 hardware page tables with W\^{}X code sealing, and exposes a path-indexed file view projected directly from the launching agent's environment binding table. It implements 125 x86-64 Linux system calls spanning file and directory I/O, virtual memory (\texttt{mmap}, \texttt{brk}, \texttt{mprotect}), process and thread creation (\texttt{clone}/\texttt{clone3}, \texttt{fork}, \texttt{execve}, \texttt{wait4}, \texttt{futex}), pipes, Unix socketpairs, signals, and polling. Each Linux process runs as an ordinary activity of its owning agent, so waits on child exits, pipes, or missing files go through the same kernel wait graph and \fault{environment-missing} fault handler.

\section{Evaluation}
\label{sec:eval}

We evaluate \sys to answer four questions: (1)~how it compares against Linux coding-agent stacks on Terminal-Bench across both ring-3 Linux compatibility and native program streams (\S\ref{sec:eval-e2e}), (2)~whether it executes real multi-turn workloads against a live hosted model (\S\ref{sec:eval-quality}), (3)~how it scales on a production trace up to 10,000 agents against CLI and event-loop baselines (\S\ref{sec:eval-trace}), and (4)~what each kernel abstraction costs and contributes (\S\ref{sec:eval-mech}--\S\ref{sec:eval-ablation}). Appendix~\ref{app:eval} lists full hardware configurations, per-task breakdowns, and numerical tables.

\subsection{Experimental Setup}
\label{sec:eval-setup}

\para{Platform and providers.} Experiments run in QEMU/KVM guests on an Intel Core Ultra~9 285K host (24 logical CPUs, 125\,GB RAM, Linux~7.0) with dedicated CPU cores. \sys runs in an 8-vCPU guest (1\,GB RAM for trace replay, 8 or 32\,GB for expanded-memory VM comparisons and Terminal-Bench, and 2--8 vCPUs for mechanism benchmarks). For Terminal-Bench, Linux CLI baselines run inside matched 8-vCPU, 32\,GB QEMU/KVM Linux VMs (plus a supplementary 64\,GB VM for 128-way \texttt{dsh} after it OOMs at 32\,GB). To separate OS overhead from cloud variance, end-to-end replay uses a deterministic stub with zero delay or \emph{uniform latency} (40\,ms TTFT plus 5\,ms/token), trace replay uses a local server reproducing recorded latencies, tokens, and overlapping tool intervals, and live validation queries hosted DeepSeek \texttt{deepseek-v4-pro} at temperature~0. We report medians across tasks and trials unless noted.

\para{Baselines.} We compare against five Linux baselines: (1)~unmodified \emph{Codex} and \emph{Claude Code}~\cite{codex-cli-2025,claude-code-2025}, one CLI process per task or owner in bubblewrap namespaces with per-step subprocesses, (2)~\emph{Codex + ResPy} and \emph{Claude + ResPy}, adding a resident Python MCP~\cite{mcp-2024} interpreter to skip per-step spawns, (3)~\emph{DeepSeek Harness} (\texttt{dsh}, Node~24) in bubblewrap for both Terminal-Bench (32\,GB matched VM plus a separate 64\,GB VM at 128 tasks) and trace replay (64\,GB host memory guard), (4)~\emph{Linux} \texttt{asyncio}, a single Python \texttt{asyncio} process invoking bubblewrap tool sandboxes, measured in a same-spec QEMU/KVM Linux VM (1, 8, and 32\,GB RAM) and as an unvirtualized host cgroup~v2 reference, and (5)~\emph{Linux} \texttt{asyncio} + \emph{sandbox}, retaining one persistent bubblewrap worker per active agent.

\subsection{End-to-End: Terminal-Bench Tasks}
\label{sec:eval-e2e}

\begin{figure*}[t]
\centering
\includegraphics[width=\textwidth]{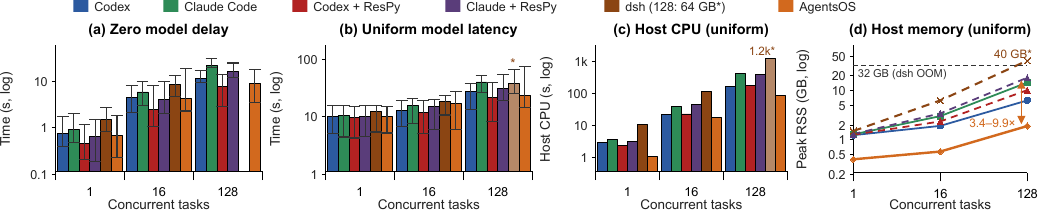}
\caption{Terminal-Bench replay (ring-3 Linux compatibility on \sys): replay completion time with (a)~zero delay (1, 16, and 128 tasks; \texttt{dsh} evaluated at 1 and 16 tasks) and (b)~uniform latency (1, 16, and 128 tasks, IQR whiskers), plus uniform-latency (c)~host CPU and (d)~peak host RSS. All systems run in 32\,GB KVM VMs except 128-way \texttt{dsh} (*), which OOMs in the 32\,GB VM (dashed line in (d)) and is plotted from a separate 64\,GB VM run.}
\label{fig:e2e}
\end{figure*}

\para{Workload and task selection.} We evaluate 37 Terminal-Bench tasks~\cite{terminal-bench-2026} spanning all five core workload categories (compilation and build, data processing, search and solving, text and formatting, and system and file operations), replaying them at 1, 16, and 128 concurrent tasks. Every system receives identical model replies and verifies outputs, isolating OS and harness overhead.

We run this 37-task subset and do not attempt the full Terminal-Bench suite for two reasons. First, many remaining tasks depend on large Linux-only scientific packages, containers, or pre-built binaries. Porting that entire Linux user-space library ecosystem into a bare-metal Rust kernel written from scratch is a large engineering task outside our scope, and running heavy pre-compiled Linux binaries inside our ring-3 layer would mostly test Linux emulation, not \sys's native kernel design. Second, our goal is to measure OS resource efficiency (memory, CPU, scheduling, wake latency, and live code and environment mechanisms) under identical tool traces. We are not measuring model accuracy or task pass rates, which depend on the cloud model and prompt loop and do not change with the OS. Figure~\ref{fig:e2e} plots medians of absolute completion time, host CPU, and peak memory across the common tasks from our 37-task suite that finish within the batch timeout on all five 32\,GB systems (plus \texttt{dsh} on its verified overlap with those tasks: 18/24 and 24/24 at 1 and 16 zero delay, 23/27 and 29/29 at 1 and 16 uniform in 32\,GB, and all 17/17 common tasks at 128 uniform in the supplementary 64\,GB VM). In the text below, we also report medians of per-task Linux/\sys ratios across completed runs. Appendix~\ref{app:eval} reports the per-task 128-way results under both uniform latency and zero delay, including tasks where Linux baselines time out and the separate 32\,GB and 64\,GB \texttt{dsh} summaries.

\para{Completion time across task types.} At 1 and 16 concurrent tasks under uniform latency, serial model waits make up most of the runtime, so Codex, Claude Code, and \sys finish in similar time (9.5 and 16.1\,s on \sys, Figure~\ref{fig:e2e}b), while Node~24 \texttt{dsh} already runs slower (11.6 and 17.8\,s, and 1.4 and 8.0\,s vs.\ 0.6 and 4.0\,s without model delay). Once concurrency reaches 128 tasks, OS scheduling, process startup, and sandbox setup overtake model waits. Without added model latency (Figure~\ref{fig:e2e}a), \sys finishes in 8.6\,s median, ahead of default Codex (11.0\,s, 1.52$\times$ median per-task speedup), Claude + ResPy (15.5\,s, 1.81$\times$), and default Claude Code (21.3\,s, 3.40$\times$). Because \sys beats every Linux baseline by 1.4--10$\times$ on short tool-heavy tasks while trailing on a few heavy ELF binaries, its median per-task speedup exceeds the ratio of overall medians, finishing fastest of all five 32\,GB systems on over half of the common zero-delay tasks (1.23$\times$ median per-task speedup over Codex + ResPy on the common set). Under uniform latency (Figure~\ref{fig:e2e}b), \sys finishes in 22.7\,s median, ahead of default Codex (26.3\,s, 1.06$\times$ per-task median), Claude + ResPy (30.2\,s, 1.06$\times$), default Claude Code (39.1\,s, 1.69$\times$), and supplementary 64\,GB \texttt{dsh} (36.6\,s replay window, 1.72$\times$ per-task median; 183.1\,s full batch wall time including 128 Node~24 process launches), even while running unmodified Linux binaries in ring~3. Codex + ResPy posts a slightly lower overall median wall time (20.4\,s at 128 uniform, 7.2\,s at 128 zero delay, and 2.3\,s at 16 zero delay) because it keeps a resident Python process inside the Linux guest without ring-3 compatibility translation, though at much higher CPU and memory cost. Because wall-clock time mixes model waits, unmodified binary compute, and OS overhead, looking at per-task results alongside CPU and memory shows where the savings come from.

Per-task results at 128 concurrency (Tables~\ref{tab:app-e1}--\ref{tab:app-e1-none} in Appendix~\ref{app:eval}) explain the wide IQR bars in Figure~\ref{fig:e2e}(a)--(b), splitting into two clear groups. On short, tool-heavy tasks such as \texttt{countdown-game}, \texttt{hello-world}, \texttt{log-summary}, and \texttt{aimo-airline-departures}, harness startup and subprocess churn dominate Linux runtime: under uniform latency, \sys finishes in 0.7--21.0\,s versus 6.1--28.9\,s on default Codex, 11.7--39.1\,s on default Claude Code, and 10.6--36.6\,s on 64\,GB \texttt{dsh} (up to 8.7--20$\times$ faster than Codex/Claude and 15$\times$ faster than \texttt{dsh}) while cutting host CPU by 5--165$\times$ against Codex/Claude and 37--555$\times$ against \texttt{dsh}. On compute-heavy tasks that spend most of their time inside large Linux binaries, such as \texttt{prove-plus-comm} (Coq), \texttt{distribution-search}, and \texttt{jq-data-processing}, \sys's ring-3 compatibility layer adds extra trap and page-fault overhead compared with the Linux guest. Those few heavy binaries push \sys's upper-quartile uniform wall time to 72.7\,s, though \sys still uses less host memory on every task.

\para{CPU and memory.} Across all concurrency levels, \sys uses the least host CPU and memory (Figure~\ref{fig:e2e}c--d). The memory gap is starkest for Node~24 \texttt{dsh}: even at 16 concurrent tasks it reaches 6.12--6.24\,GB RSS and 106.6--115.4\,s CPU (11--12$\times$ the memory and 8$\times$ the CPU of \sys), and at 128 concurrent tasks inside the matched 32\,GB Linux VM, the \texttt{hello-world} qualification batch runs out of memory before any lane finishes (0/128 lanes completed, 19 Linux kernel OOM kills, 32.0\,GB peak host RSS; the remaining 36 tasks are not admitted at 32\,GB). Doubling the Linux guest to 64\,GB eliminates guest OOM kills and lets \texttt{dsh} verify 34/37 tasks (3 hit the 900\,s batch timeout, 49.4\,s median replay time and 40.42\,GB peak RSS across all 34 verified tasks). On the 17 common 128-way uniform tasks, \sys consumes 79.7\,s of host CPU versus 149.1--384.5\,s on Codex and Claude Code variants (1.7--5.4$\times$ per-task savings) and 1,173.6\,s on 64\,GB \texttt{dsh} (15.3$\times$ per-task median reduction, 14.7$\times$ overall median), and peaks at 1.82\,GB host RSS versus 6.12--9.94\,GB for Codex variants (3.4--5.4$\times$), 14.26--17.96\,GB for Claude Code variants (7.9--9.9$\times$), and 40.18\,GB for 64\,GB \texttt{dsh} (22.6$\times$ per-task median, 22.1$\times$ overall median). Under zero model delay at 128 concurrent tasks, where OS overhead is not masked by model waits, savings over Codex and Claude Code widen to 3.1--8.6$\times$ less host CPU (34.2\,s vs.\ 127.8--333.2\,s) and 5.0--14.5$\times$ less peak memory (1.12\,GB vs.\ 6.14--17.91\,GB). The ResPy baselines expose Linux's structural trade-off: attaching a resident Python MCP process to each CLI avoids per-step interpreter startup, but inflates Linux RSS by 1.3--1.6$\times$ while barely reducing host CPU because per-step sandboxing and IPC still run on every tool call. Hosting all 128 tasks as lightweight activities inside one kernel eliminates both duplicate runtimes and process churn.

\begin{table}[t]
\centering
\scriptsize
\setlength{\tabcolsep}{2.2pt}
\begin{tabular}{@{}lrrrrr@{}}
\toprule
\textbf{Task (128-way)} & \textbf{\sys} & \textbf{Codex} & \textbf{Cdx+R} & \textbf{Claude} & \textbf{Cld+R} \\
\midrule
\multicolumn{6}{@{}l}{\emph{Batch completion time in s (Linux/\sys speedup)}} \\
\texttt{hello-world} & \textbf{5.8} & 15.7 (2.7$\times$) & 15.6 (2.7$\times$) & 36.5 (6.3$\times$) & 41.6 (7.1$\times$) \\
\texttt{log-summary} & \textbf{13.4} & 18.6 (1.4$\times$) & 21.1 (1.6$\times$) & 44.3 (3.3$\times$) & 42.8 (3.2$\times$) \\
\texttt{html-finance} & 24.0 & 15.2 (0.6$\times$) & 17.4 (0.7$\times$) & 38.6 (1.6$\times$) & 40.2 (1.7$\times$) \\
\midrule
\multicolumn{6}{@{}l}{\emph{Guest CPU time in s (Linux/\sys reduction)}} \\
\texttt{hello-world} & \textbf{1.6} & 58.9 (36$\times$) & 57.4 (35$\times$) & 145.1 (90$\times$) & 157.6 (97$\times$) \\
\texttt{log-summary} & \textbf{4.5} & 74.2 (16$\times$) & 67.8 (15$\times$) & 185.1 (41$\times$) & 177.8 (39$\times$) \\
\texttt{html-finance} & \textbf{18.1} & 55.0 (3.0$\times$) & 69.0 (3.8$\times$) & 150.3 (8.3$\times$) & 163.4 (9.0$\times$) \\
\bottomrule
\end{tabular}
\caption{Native program-stream execution on \sys versus Linux CLIs (default and ResPy, abbreviated Cdx+R and Cld+R) at 128 concurrent tasks under uniform latency, with both \sys and Linux CLIs running inside same-spec 8-vCPU, 32\,GB KVM VMs (\texttt{html-finance} denotes \texttt{html-finance-verify}).}
\label{tab:modeb}
\end{table}

\para{Native program-stream execution.} The ring-3 numbers above show \sys's baseline when running unmodified Linux binaries against Linux CLIs in matched 32\,GB KVM VMs. Table~\ref{tab:modeb} compares executing tasks directly as native program streams against Linux CLIs in those same 8-vCPU, 32\,GB KVM VMs at 128 concurrency (reporting KVM guest CPU and VM wall time), removing ELF loading, shell startup, and ring-3 privilege transitions on \sys. On lightweight tasks, guest CPU drops by 35--97$\times$ on \texttt{hello-world} (1.6\,s CPU, 5.8\,s wall time, 2.7--7.1$\times$ faster than all four Linux CLI configurations) and 15--41$\times$ on \texttt{log-summary} (4.5\,s CPU, 13.4\,s wall time, 1.4--3.3$\times$ faster). On the more compute-heavy \texttt{html-finance-verify}, native streams trail Codex in wall time (24.0 vs.\ 15.2--17.4\,s) yet still finish 1.6--1.7$\times$ faster than Claude Code while cutting guest CPU by 3.0--9.0$\times$ across all four baselines (18.1\,s).

\subsection{Live Hosted Model Validation}
\label{sec:eval-quality}

To verify end-to-end execution with live inference, we ran all 37 Terminal-Bench tasks against \texttt{deepseek-v4-pro}. \sys drove real multi-turn model calls over kernel TLS/SSE and bound shell and file tools across all 37 tasks, validating the recorded traces replayed at 1--128 concurrency in \S\ref{sec:eval-e2e}. During live execution across the 37 tasks, agent turns naturally triggered 184 \fault{environment-missing} faults when generated commands referenced unbound paths, utilities, or helpers. In each case, the kernel paused the activity in place, delivered the missing-binding fault to the owning agent, and resumed execution after binding without discarding intermediate workspace state. Because Terminal-Bench tasks target Linux CLI tools, we also verified separately that \texttt{deepseek-v4-pro} generates valid stream-ISA fragments directly from task prompts and executes them natively on \sys.

\subsection{Production Trace Replay at Scale}
\label{sec:eval-trace}

\begin{figure*}[t]
\centering
\includegraphics[width=\textwidth]{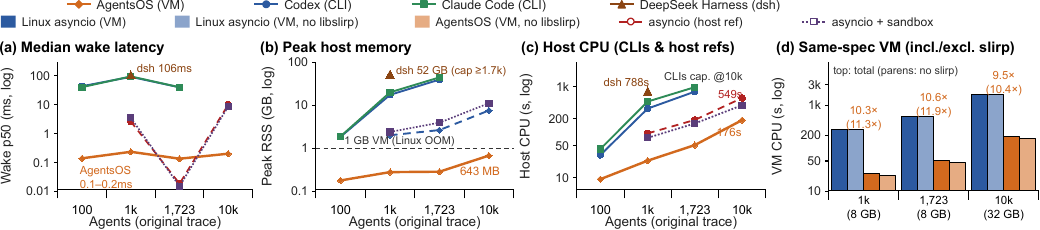}
\caption{Production trace replay (busiest 15-minute window, overlapping tool calls) across 100, 1,000, 1,723 (original), and 10,000 agents. (a) Wake latency (p50). (b) Peak host RSS, marking the 1\,GB Linux \texttt{asyncio} OOM ceiling and 64\,GB \texttt{dsh} guard. (c) Host CPU for CLIs, host \texttt{asyncio} references (cgroup~v2), and \sys. (d) Same-spec QEMU/KVM VM CPU (8\,GB at 1k and 1,723, 32\,GB at 10k) showing both total CPU (darker) and CPU excluding \texttt{libslirp} (lighter), with Linux/\sys ratios.}
\label{fig:trace}
\end{figure*}

\para{Workload and wake latency.} We replay the busiest 15-minute window of the production trace while preserving overlapping tool intervals at 100, 1,000, 1,723 (exact trace: 1,229 turns, 656 active agents, 8,640 model segments), and 10,000 agents (7,200 turns, 27,000 calls), plus 1,000 agents at 4$\times$ and 16$\times$ arrival compression. \sys completes every turn with zero missed, duplicated, or mismatched deliveries. Median wake latency stays flat at 0.12--0.22\,ms from 100 to 10,000 agents (Figure~\ref{fig:trace}a), keeping scheduling overhead within 0.54--1.30\% of active turn time. At 4$\times$ and 16$\times$ compression, \sys wake p50 stays at 0.28 and 0.39\,ms (scheduling share 4.5\% and 16.1\%), whereas Linux CLIs climb to 95--108\,ms already at 4$\times$. When a second event arrives for an agent that is still mid-turn, \sys queues it so turns of the same agent stay in order. Overall wake p99 therefore includes waiting behind multi-second model turns (11.0\,s at 10,000 agents), while system wake p99 excluding that same-agent wait stays at 13--97\,ms. At 1$\times$ rate, Linux CLIs take 38--106\,ms (median) to wake because they spawn new processes. Unvirtualized host \texttt{asyncio} wakes in 0.013--0.016\,ms on the unscaled 1,723-agent window because arrivals are spaced further apart, then slows to 2.4--9.6\,ms under the denser bursts at 1,000 and 10,000 agents, while \sys stays flat at 0.12--0.22\,ms at every scale.

\para{Capacity and memory.} Decoupling sleeping agent state from execution stacks lets \sys host 1,000, 1,723, and 10,000 agents inside a 1\,GB VM, peaking at 262, 268, and 643\,MB host RSS (Figure~\ref{fig:trace}b). Under the same 1\,GB budget, single-process Linux \texttt{asyncio} OOMs at all three scales with zero completed turns. On the bare host, per-agent CLI runtimes exhaust memory well before 10,000 agents: Codex and Claude Code reach 38.6 and 43.4\,GB at 1,723 agents and fail capacity at 10,000, while \texttt{dsh} reaches 51.8\,GB at 1,000 and trips the 64\,GB guard at 1,723 and 10,000. Even after expanding VM memory to 8 and 32\,GB, Linux \texttt{asyncio} still uses 7.1--10.2$\times$ more RSS than \sys (1.88--7.22\,GB vs.\ 0.26--0.71\,GB), because the guest OS, Python runtime, and concurrent bubblewrap tool sandboxes scale with active turns, whereas \sys swaps dormant context and retains only compact identity and subscription state in RAM. Keeping persistent sandboxes (\texttt{asyncio} + sandbox) uses even more memory (up to 10.7\,GB on the host) and runs out of memory inside a Linux VM at 1,723 agents.

\para{Host CPU across CLIs and event-loop baselines.} Against Linux CLIs (Figure~\ref{fig:trace}c), \sys's CPU advantage widens steadily with fleet size: 3.5--4.7$\times$ at 100 agents, 14.5--20.8$\times$ at 1,000--1,723 agents (49.0\,s vs.\ 763--958\,s at 1,723) and 15.2--22.5$\times$ under 4$\times$ compression, and over 30$\times$ against \texttt{dsh} at 1,000 agents (22.0--25.9\,s vs.\ 788\,s). Idle CLI runtimes and per-turn process churn compound as more agents coexist, while sleeping \sys agents consume no CPU.

To test whether consolidating agents into one user-space event loop on Linux closes this gap, Figure~\ref{fig:trace}d compares \sys against Linux \texttt{asyncio} in identical VMs (8\,GB at 1k and 1,723, 32\,GB at 10k) under byte-identical HTTP traffic. Across 1,000 to 10,000 agents, \sys uses 9.5--10.6$\times$ less total QEMU CPU (25.9--184.3 vs.\ 265.6--1,752.3\,s), widening to 10.4--11.9$\times$ excluding \texttt{libslirp}. Thread-level QEMU attribution (Table~\ref{tab:app-e3}) shows that over 99\% of the CPU savings come from guest vCPU work (166.8 vs.\ 1,736.5\,s at 10k), with similar \texttt{libslirp} overhead on both VMs (17.4 vs.\ 15.8\,s). Even with a single harness process, Linux still creates a tool process, sets up a bubblewrap namespace, and crosses the user/kernel boundary on every turn. That OS cost exceeds virtualization overhead: even unvirtualized bare-host \texttt{asyncio} and \texttt{asyncio} + sandbox burn 2.1--3.6$\times$ more CPU than virtualized \sys in the expanded-memory VMs (and up to 4.1$\times$ vs.\ the 1\,GB VM).

\subsection{Mechanisms and Crowded Scheduling}
\label{sec:eval-mech}

\begin{figure*}[t]
\centering
\includegraphics[width=\textwidth]{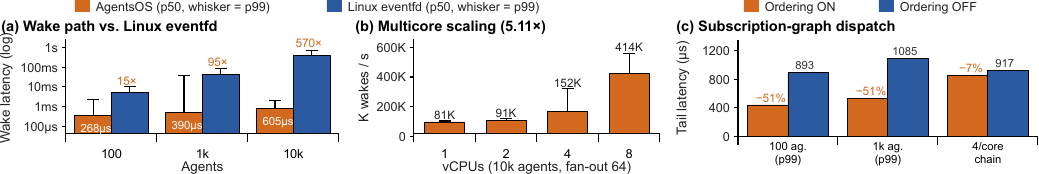}
\caption{Coordination and subscription-graph scheduling. (a) Wake latency of \sys vs.\ Linux \texttt{eventfd} (p50 bars, p99 whiskers, speedup above blue bars). (b) Multicore wake throughput across 1--8 vCPUs at 10,000 agents, fan-out 64 (whiskers show max). (c) Subscription-graph crowded dispatch: crowded wake p99 and 4-job/core stream chain tail with ordering ON vs.\ OFF.}
\label{fig:sleep-wake}
\end{figure*}

\para{Footprint, wake path, and multicore scaling.} Because sleeping agents swap out context and hold no execution stack, fixed subscription-table overhead amortizes across the population down to 731--846\,B/agent across 100--10,000 agents with two subscriptions (orders of magnitude below 114--174\,MB waiting Linux CLIs). On the wake path (Figure~\ref{fig:sleep-wake}a), kernel-indexed matching keeps publish-to-wake latency sub-millisecond across 100 to 10,000 agents (268--605\,$\mu$s, with a 0.77\,$\mu$s hot-path match). Linux \texttt{eventfd} instead scales linearly with descriptor fan-out and thread wakeups, climbing from 4.12\,ms to 344\,ms (p99 up to 683\,ms), making \sys 15--570$\times$ faster. Across 1--8 vCPUs at 10,000 agents and fan-out 64 (Figure~\ref{fig:sleep-wake}b), wake throughput scales 5.11$\times$ from 81.1K to 414.4K wakes/s (553.6K max), exceeding the trace's 2.97 events/s peak by five orders of magnitude.

\para{Subscription-graph crowded scheduling.} Exposing inter-agent wait edges to the scheduler curbs tail latency under congestion (Figure~\ref{fig:sleep-wake}c). Subscription-graph ordering cuts crowded wake p99 by 51.1\% at 100 agents (893 to 437\,$\mu$s) and 51.4\% at 1,000 (1,085 to 527\,$\mu$s), and trims 4-job/core stream chain tails by 6.9\% (917 to 854\,$\mu$s, with a 15.1\% median per-seed reduction). Because priority promotion triggers only under queue pressure (zero ranking scans across idle waves), batch wall time is unchanged and host CPU stays within $-2.1\%$ to $+4.4\%$.

\begin{figure}[t]
\centering
\includegraphics[width=\columnwidth]{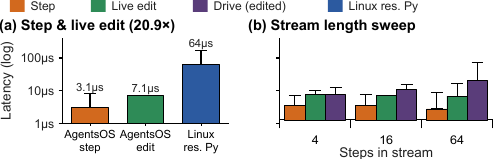}
\caption{Program-stream execution (p50 bars, p99 whiskers). (a) Native step (3.1\,$\mu$s) and live edit (7.1\,$\mu$s) vs.\ Linux resident Python (64.1\,$\mu$s). (b) Sweep across 4, 16, and 64 steps.}
\label{fig:stream-perf}
\end{figure}

\para{Program streams.} Translating generated fragments directly to native x86-64 eliminates interpreter dispatch on the hot path (Figure~\ref{fig:stream-perf}a). A 1,024-iteration native step takes 3.07\,$\mu$s (8.03\,$\mu$s p99), 20.9$\times$ faster than resident Linux Python (64.1\,$\mu$s, 172\,$\mu$s p99), and live edits take effect in 7.12\,$\mu$s. Across 4 to 64 steps (Figure~\ref{fig:stream-perf}b), both per-step execution (2.23--2.91\,$\mu$s) and live edge replacement (5.72--6.40\,$\mu$s) stay flat because fragments jump and rewire through constant-time edge-table entries, while full drive latency grows linearly with step count (6.27 to 17.7\,$\mu$s).

\begin{figure}[t]
\centering
\includegraphics[width=\columnwidth]{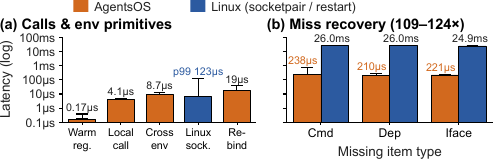}
\caption{Environment primitives and miss recovery (p50 bars, p99 whiskers). (a) Call and binding primitives vs.\ Linux \texttt{socketpair} (p50 6.1\,$\mu$s, p99 123\,$\mu$s). (b) Miss recovery after 8 work blocks vs.\ Linux exit-fix-restart.}
\label{fig:env-perf}
\end{figure}

\para{Environments and miss recovery.} Crossing an environment switches only the binding-table pointer in one address space, keeping operations in low microseconds (Figure~\ref{fig:env-perf}a): warm region calls take 0.17\,$\mu$s, local and cross-environment calls take 4.05--8.67\,$\mu$s (12.7\,$\mu$s p99), and live rebinds take 18.8\,$\mu$s. Median call cost matches Linux \texttt{socketpair} IPC (6.14\,$\mu$s), while avoiding cross-process scheduling jitter tightens p99 by 9.7$\times$ (vs.\ 123\,$\mu$s). On missing resources (Figure~\ref{fig:env-perf}b), an 8-block job pauses in place, binds the missing command, dependency, or interface, and finishes in 210--238\,$\mu$s with all 8 blocks intact, versus 24.9--26.0\,ms to exit and recompute on Linux (109--124$\times$ slower, scaling linearly with prior work in Figure~\ref{fig:background}d).

\subsection{Ablation Study}
\label{sec:eval-ablation}

\begin{figure}[t]
\centering
\includegraphics[width=\columnwidth]{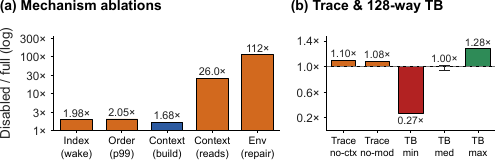}
\caption{Ablations (disabled divided by full, 1$\times$ = no change). (a) Mechanism ablations for index, ordering, prefix context sharing, and in-place repair. (b) Host CPU on the 10k trace and 128-way zero-delay local-HTTP Terminal-Bench wall time without model I/O pooling (min, median with IQR, and max).}
\label{fig:ablation}
\end{figure}

\para{Mechanism ablations.} Disabling one kernel mechanism at a time isolates each design contribution (Figure~\ref{fig:ablation}a). Removing the subscription index at 10,000 agents replaces 6,168 index lookups with 123.4M linear scans, raising wake latency by 1.98$\times$ (1.28$\times$ at p99). Disabling subscription-graph ordering doubles crowded wake p99 (2.05$\times$). Removing prefix-aligned context sharing increases sealed context reads by 26.0$\times$ (110.4K to 2.87M), replaces zero-copy sharing with 5.49\,GB of copied prompt bytes, and slows context construction by 1.68$\times$. Replacing in-place environment repair with exit-and-restart slows miss recovery by 112$\times$ (109--124$\times$).

\para{End-to-end ablations.} Figure~\ref{fig:ablation}b shows end-to-end effects. On the 10k production trace over kernel TLS, relative to its matched full baseline (181.5\,s), disabling prefix sharing raises host CPU by 1.10$\times$ (199.1\,s) from extra prompt copies, and disabling model I/O pooling raises CPU by 1.08$\times$ (195.9\,s) by turning 259 pooled connections into 27,000 TLS handshakes (wake p99 stays 1.00$\times$). On 128-way Terminal-Bench under zero-delay plain local HTTP, disabling model I/O pooling gives a 1.00$\times$ median ratio (IQR 0.94--1.02$\times$): pooling speeds up over half of the completed tasks by up to 1.28$\times$ (\texttt{countdown-game}, 1.74 vs.\ 2.23\,s) and 1.16$\times$ (\texttt{gomoku-planner}), while slowing several short zero-delay bursts down to 0.27$\times$ (\texttt{log-summary}, 10.54 vs.\ 2.86\,s) and 0.51$\times$ (\texttt{hello-world}, 3.61 vs.\ 1.86\,s). Because local plain HTTP incurs no TLS handshake cost, tail queuing inside the shared connection pool can outweigh connection reuse on short 128-way bursts, a concurrency bottleneck we leave for future tuning (\S\ref{sec:conclusion}).

\section{Discussion}
\label{sec:discussion}

\para{Self-evolving interfaces and system agents.}
Because main loops, tools, streams, and environments are all kernel objects backed by binding and edge tables, agents can extend the OS while it runs. When an agent handles an \fault{environment-missing} fault by writing a stream for a new interface, other agents can reuse it immediately through \texttt{alias} or \texttt{env.save}/\texttt{env.restore}. System agents such as the matcher and organizer can also be swapped out at turn or fragment boundaries without rebooting. Deciding who is allowed to change shared kernel services, and how to test those changes safely before rollout, remains open work.

\para{Trust and isolation scope.}
\sys is designed for a single user or a cooperating team sharing one machine. Software checks on streams (\S\ref{sec:isa}) and capability-style binding tables (\S\ref{sec:env-def}) contain bugs, stray writes, infinite loops, and unintended access without the cost of hardware privilege switches or TLB flushes. Defending against hostile cloud tenants and hardware side channels on shared multi-tenant servers is outside our scope. Unmodified Linux binaries stay isolated in hardware ring~3 (\S\ref{sec:impl}).

\para{Local models and moving more work to native streams.}
Our prototype calls cloud models over kernel TLS, though the same kernel model I/O path can talk to small local models. Running a fast local model for short internal hooks, such as the natural-language matcher or simple fault repairs, would cut latency without changing any kernel abstraction. Our evaluation (\S\ref{sec:eval-e2e}) also shows a clear gap between ring-3 Linux compatibility (broad tool support with 3.4--9.9$\times$ less memory and 1.7--5.4$\times$ less CPU at 128 tasks under uniform latency, yet slower wall time on heavy ELF binaries) and native program streams (3.0--97$\times$ less guest CPU). Training models to write stream-ISA fragments reliably, or compiling common languages ahead of time into stream fragments, would move more workloads onto the faster native path.

\section{Related Work}
\label{sec:related}

\sys adapts ideas from AI agent systems and operating systems to workloads whose concurrency, code, and resource bindings change while tasks run.

\subsection{Agent Frameworks and Host Resource Control}
\label{sec:rel-agents}

Early LLM agent loops alternated between reasoning and structured tool calls~\cite{react-iclr23}. Later coding and generalist harnesses run shell commands, edit files, and execute generated code directly in a workspace~\cite{codeact-icml24,swe-agent-neurips24,openhands-iclr25,codex-cli-2025,claude-code-2025}. To avoid starting a fresh interpreter on every step, Jupyter~\cite{jupyter-elpub16} and OpenHands~\cite{openhands-iclr25} keep a persistent Python runtime alive across turns. Beyond single-session assistants, multi-agent and event-driven frameworks coordinate long-lived or specialized agents across conversations, roles, and background triggers~\cite{generative-agents-uist23,autogen-colm24,metagpt-iclr24,proactive-agent-iclr25,ambient-agents-2025}.

Several systems add OS-inspired abstractions or resource controls atop conventional operating systems. MemGPT~\cite{memgpt-arxiv23} borrows virtual-memory ideas to page context between an LLM's context window and external storage. AIOS~\cite{aios-colm25} runs a user-space agent layer that schedules model requests, mediates tool access, and manages context across concurrent agents. The Model Context Protocol (MCP)~\cite{mcp-2024} standardizes how LLM applications discover and exchange tools, resources, and prompts across external servers, while AgentCgroup~\cite{agentcgroup-arxiv26} bounds per-tool-call CPU and memory spikes on Linux using cgroups and eBPF. All of these systems keep the host OS unchanged so they deploy on existing machines right away. \sys takes the clean-slate path and moves core harness mechanisms into the kernel. Representing agents, subscriptions, and contexts as native kernel objects exposes wake dependencies directly to the scheduler (\S\ref{sec:subgraph}), keeps code interfaces and model tool definitions in one binding table (\S\ref{sec:env-def}), and runs generated low-level code without an interpreter or per-step subprocesses (\S\ref{sec:streams}).

\subsection{Cloud Agent Orchestration and LLM Serving}
\label{sec:rel-serving}

Recent work optimizes remote LLM inference and cloud orchestration. Serving engines improve GPU memory efficiency and prefix reuse across multi-turn and branching prompts through paged KV-cache management in vLLM~\cite{vllm-sosp23}, RadixAttention and structured program execution in SGLang~\cite{sglang-neurips24}, and modular attention reuse in Prompt Cache~\cite{prompt-cache-mlsys24}. At the multi-request and workflow level, Parrot~\cite{parrot-osdi24} exposes data dependencies across LLM calls via semantic variables to guide serving-side scheduling and cache sharing. Agentix~\cite{agentix-nsdi26} tracks program-level state across multi-call agent runs to schedule requests and avoid head-of-line blocking, while Murakkab~\cite{murakkab-osdi26} decouples declarative workflow logic from deployment choices to pick models and hardware placements across cloud clusters.

\sys runs on the local host, not on GPU clusters, and complements these serving systems. Remote engines optimize token generation, KV-cache reuse, and cluster placement, whereas local agents still spend host memory, CPU, and latency managing idle instances, event dispatch, tool isolation, and prompt serialization. \sys targets those local costs and aligns its kernel primitives with remote prefix caching: content-addressed sealed context segments let \texttt{agent.fork} branch without copying local memory while deriving a shared \texttt{prompt\_cache\_key} from the common prefix, and token-limit trimming keeps shared prefixes intact ahead of newer turns (\S\ref{sec:agent-fork}).

\subsection{Actor Runtimes, Serverless, and OS Event Interfaces}
\label{sec:rel-actors}

Actor and serverless runtimes have long multiplexed many mostly idle logical entities onto limited hardware. Erlang~\cite{erlang-hopl07} pioneered lightweight isolated processes with asynchronous message passing and supervisor-based recovery, and Ray~\cite{ray-osdi18} combines dynamic tasks with stateful actors for distributed AI workloads. Closest in spirit to \sys's separation of long-lived agents from transient activities are Orleans' virtual actors~\cite{orleans-socc11}, which decouple perpetual actor identity from physical activation so idle actors deactivate and reactivate transparently on incoming messages. In stateful serverless systems, Durable Functions~\cite{durable-functions-oopsla21} replays logged histories so long-running workflows can suspend across waits, while Boki~\cite{boki-sosp21} gives functions fast, fault-tolerant shared logs for state and coordination.

At the single-host layer, classic server runtimes contrasted staged event-driven execution in SEDA~\cite{seda-sosp01} with scalable user-level threads in Capriccio~\cite{capriccio-sosp03}. Kernel event interfaces such as \texttt{kqueue}~\cite{kqueue-freenix01} and \texttt{io\_uring}~\cite{iouring-2019} reduce per-operation syscall overhead for high-concurrency I/O, while Shenango~\cite{shenango-nsdi19} and Caladan~\cite{caladan-osdi20} reallocate CPU cores at microsecond timescales to protect latency-sensitive workloads. Prior OS work has also documented the high cost of POSIX \texttt{fork()} for frequent task creation~\cite{fork-hotos19}. When an actor runtime or user-space event loop runs on a thread-oriented OS, two gaps remain. Inter-agent subscriptions and wait graphs stay in user space, leaving the kernel scheduler to see only threads waiting on descriptors, and launching a local tool still creates and tears down an OS process and sandbox. \sys moves agent identity, kernel-wide subscriptions, swap-backed sleep, and stackless waits into the kernel (\S\ref{sec:agents}), so one mechanism handles wake-ups, critical-path scheduling, and waits on models, tools, or faults.

\subsection{Extensible Kernels, Scheduling, and Safe-Language OSes}
\label{sec:rel-kernels}

Operating systems have long explored how to let workloads tailor OS abstractions and scheduling without losing protection. Hydra~\cite{hydra-sosp75} separated kernel mechanism from policy, and microkernels such as L4~\cite{l4-sosp95} and formally verified seL4~\cite{sel4-sosp09} move OS services into isolated user-space servers. Exokernel~\cite{exokernel-sosp95} multiplexes raw hardware so application library OSes define their own abstractions, whereas SPIN~\cite{spin-sosp95} loads type-safe extensions directly into the kernel to customize behavior without IPC crossings. For CPU scheduling, Scheduler Activations~\cite{sched-activations-tocs92} coordinated user-level threads with kernel processor allocation via upcalls, while ghOSt~\cite{ghost-sosp21} and Linux's \texttt{sched\_ext}~\cite{sched-ext-2024} enable custom thread-scheduling policies through user-space delegation and in-kernel BPF programs, respectively. \sys shares Exokernel's goal of task-specific OS interfaces and SPIN's use of safe in-kernel execution, but builds them around agents, not static library OSes or OS threads. Environments grow while tasks run (\S\ref{sec:env}), and the scheduler reads kernel-maintained subscription graphs directly without relying on opaque user-space wait graphs (\S\ref{sec:subgraph}).

\sys also builds on safe-language operating systems. Single-address-space kernels such as Singularity~\cite{singularity-osr07}, Theseus~\cite{theseus-osdi20}, and RedLeaf~\cite{redleaf-osdi20} rely on language-enforced type and memory safety to run kernel services and application domains in one privilege level without hardware mode switches or page-table flushes. Theseus further demonstrates live replacement of OS components at runtime through compiler-enforced state management. Other safe-language kernels pair a memory-safe kernel with hardware-isolated user processes, including Tock~\cite{tock-sosp17} for MPU-protected microcontrollers, Biscuit~\cite{biscuit-osdi18} for a Go-based POSIX kernel, and Asterinas~\cite{asterinas-atc25} for a Linux ABI-compatible Rust framekernel with a small unsafe TCB. \sys adopts the single-address-space Rust model of Theseus and RedLeaf for native program streams while keeping a hardware-isolated ring-3 domain for unmodified Linux tools (\S\ref{sec:domains}). Whereas Singularity seals software-isolated processes ahead of time and Theseus targets programmer-authored crate replacements, \sys runs short native fragments that agents generate and splice mid-run while the kernel verifies and translates each fragment in microseconds.

\subsection{Runtime Code Generation, SFI, and AI Code Synthesis}
\label{sec:rel-codegen}

Synthesis~\cite{synthesis-sosp89} pioneered runtime code generation inside an OS kernel by emitting machine code specialized for live execution state, and copy-and-patch compilation~\cite{copy-and-patch-oopsla21} emits native code in microseconds by stitching pre-built binary stencils with patched immediates. To confine untrusted code without hardware privilege switches, software fault isolation (SFI)~\cite{sfi-sosp93}, Native Client~\cite{nacl-sp09}, and WebAssembly~\cite{wasm-pldi17} enforce control-flow and memory bounds through validation and sandboxing checks. For kernel extensions, Proof-Carrying Code~\cite{pcc-osdi96} and abstract-interpretation verifiers such as PREVAIL~\cite{prevail-pldi19} check safety statically. More recently, KFlex~\cite{kflex-sosp24} combines static verification of kernel-owned resources with lightweight runtime checks for extension-owned resources, while Rex~\cite{rex-atc25} replaces the restrictive eBPF bytecode verifier with safe Rust compilation and a lightweight runtime.

In parallel, AI systems have begun generating low-level code directly, from reinforcement-learning discovery of faster assembly routines in AlphaDev~\cite{alphadev-nature23} to LLM-driven discovery of algorithms and compute kernels in AlphaEvolve~\cite{alphaevolve-arxiv25}. \sys's stream translator (\S\ref{sec:isa}) combines copy-and-patch stencil emission with SFI bounds checks to install verified native x86-64 fragments in microseconds, echoing KFlex's pairing of fast static validation and targeted runtime guards. The main shift is how running code interacts with its author. Prior systems generate or confine code whose logic is fixed ahead of time, and treat missing targets or runtime faults as errors. \sys treats an executing program as live and incomplete: mutable edge tables support concurrent edits, boundary probes, and copy-on-write trials at fragment boundaries (\S\ref{sec:edits}), while \fault{code-missing} and runtime faults pause the activity with its registers and memory regions intact so an agent can supply, optimize, or repair code in place. Over the longer term (\S\ref{sec:stream-vision}), this same mechanism points toward decomposing static applications into dynamically recombined streams.

\subsection{Dynamic Namespaces, Capabilities, and Sandboxes}
\label{sec:rel-env}

\sys's environments build on classical work in dynamic naming and capabilities. Multics~\cite{multics-cacm68} introduced segmented virtual memory and dynamic linking via linkage faults, trapping references to unresolved segments so the linker could locate and map them on demand. This mechanism is the closest historical precedent to an \fault{environment-missing} fault. Plan~9~\cite{plan9-osr93} generalized per-process namespaces so each task builds its own uniform view of local and remote resources. Capability systems from CAP~\cite{cap-sosp77} and EROS~\cite{eros-sosp99} to Capsicum~\cite{capsicum-sec10} and CHERI~\cite{cheri-isca14} tie access authority to unforgeable references, not ambient global names. \sys unifies Multics-style memory regions and callable interfaces in one capability-style binding table (\S\ref{sec:env-def}), supporting zero-copy sharing through \texttt{alias} entries and revocation at fragment boundaries. Where Multics resolves linkage faults through a fixed directory search and conventional capability systems fail when a task lacks a capability, \sys routes \fault{environment-missing} faults to an owning agent that can bind an existing object, write a new stream implementing the requested interface, or deny the call, then resume the paused activity in place (\S\ref{sec:envfault}).

Modern isolation and serverless systems combine strong containment with fast startup in several ways. Firecracker~\cite{firecracker-nsdi20} provides multi-tenant hardware isolation in lightweight KVM microVMs. gVisor~\cite{gvisor-hotcloud19} isolates unmodified Linux applications inside a user-space application kernel that intercepts system calls, while Graphene~\cite{graphene-eurosys14} runs multi-process Linux applications in cooperating library OSes over a narrow host interface. MirageOS~\cite{mirage-asplos13} and Unikraft~\cite{unikraft-eurosys21} compile single-address-space unikernels tailored to individual applications for minimal footprint and fast boot. To cut serverless cold-start latency further, SOCK~\cite{sock-atc18} pre-warms interpreter zygotes, Catalyzer~\cite{catalyzer-asplos20} restores sandboxes from pre-initialized snapshots, and Holmes et al.~\cite{snapshots-osdi26} optimize process-snapshot restoration for near-warm starts. These systems deliver strong isolation and fast startup when a task's filesystem image, dependencies, and interfaces are known up front, yet an unprovisioned file, library, or tool hit mid-run still fails with an error and requires a restart after reprovisioning. Within its single-user or cooperating-team trust scope (\S\ref{sec:discussion}), \sys makes the complementary trade-off: environments start nearly empty, branch and snapshot at binding-table granularity in microseconds, and grow on demand across both native streams and ring-3 Linux binaries without discarding in-memory state.

\section{Conclusion}
\label{sec:conclusion}

We presented \sys, a bare-metal Rust kernel that moves agent harness mechanisms into the OS. By separating long-lived agents from short-lived activities, running generated code as live program streams, and resolving memory and interfaces through on-demand environments, \sys avoids the process and static-sandbox costs of conventional OSes while still running unmodified Linux tools. On production-trace replay, \sys scales to 10,000 agents in 643\,MB using 9.5--10.6$\times$ less CPU than a same-spec Linux \texttt{asyncio} VM (10.4--11.9$\times$ minus \texttt{libslirp}, 14--22$\times$ vs.\ CLIs). On 128-way Terminal-Bench, it cuts memory by 3.4--9.9$\times$ and CPU by 1.7--5.4$\times$ over Codex and Claude Code under uniform latency (22$\times$ and 15$\times$ over \texttt{dsh}, which OOMs at 32\,GB and requires 64\,GB; 5.0--14.5$\times$ and 3.1--8.6$\times$ vs.\ Codex and Claude Code without model delay, and 3.0--97$\times$ less guest CPU as native streams), and recovers from missing-resource faults 109--124$\times$ faster than restarting on Linux.

\para{Engineering gaps.}
Turning \sys from a research prototype into a daily-use OS requires closing several clear gaps. First, concurrency needs deeper work: wake throughput scales 5.11$\times$ across 8~vCPUs, yet scaling to large many-core servers will require finer-grained sharding in state storage, page allocation, and the ring-3 Linux layer. Second, \sys does not yet have a full permission system. Binding tables isolate accidental mistakes inside a single-user or cooperating-team machine, whereas multi-user deployments need user-level access policies, audit logs, and safe revocation across shared objects and self-modified interfaces. Third, the block device currently acts only as swap space for sleeping agents, so crash-consistent storage and reboot recovery remain to be built.

\para{Limits of multi-agent workloads and runtime code generation.}
Two broader shifts could also limit how far these ideas reach. First, as frontier models gain larger context windows and stronger reasoning, jobs that today split across many cooperating agents may fold back into a single stronger model, reducing how many concurrent agents a local OS needs to juggle. Second, language-model code generation is orders of magnitude slower than CPU execution: a cloud model takes milliseconds to seconds to emit a low-level fragment, while an x86-64 core runs it in microseconds. Reusing generated fragments across turns, tasks, and agents is therefore essential. Once cloud token fees, GPU energy, and inference latency are counted alongside local CPU savings, asking a frontier model to write low-level code on the fly for one-off work often costs more overall than calling existing libraries or compiled tools. Live program streams make economic sense mainly when code is written once and run many times, or when cheap local models and fast compiler frontends emit fragments for the same verifiable stream ISA.

\para{From ``Why do it?'' to ``Why not?''}
We also recognize that improving existing OSes (combining Linux cgroups, eBPF, \texttt{sched\_ext}, \texttt{io\_uring}, lighter sandboxes, and better user-space runtimes) can probably meet most practical needs of AI agents without replacing the kernel. In the past, the sheer effort of writing an OS from scratch forced every clean-slate kernel project to answer ``\emph{Why do it?}''. With modern AI coding tools, building systems software is far cheaper. \sys itself, a 173K-line bare-metal Rust kernel with SMP, networking, TLS, a verified stream translator, and a 125-syscall Linux compatibility layer, was built with coding agents. That shift lets the systems community turn ``\emph{Why do it?}'' into ``\emph{Why not?}''. When building a working bare-metal prototype from scratch is practical, reinventing the wheel becomes a real way to test bold abstractions, from agent-native scheduling and live-editable code streams to on-demand environments, finding ideas that can grow into standalone systems or feed back into mainstream OSes.

\bibliographystyle{plain}
\bibliography{references}

\clearpage
\appendix
\section{Complete Kernel Primitives and Activity State Machine}
\label{app:primitives}

This appendix documents the unified activity lifecycle, wait conditions, and resume encodings shared across system agents, native program streams, and ring-3 Linux executions (Table~\ref{tab:app-activity}), followed by the complete catalog of built-in kernel interfaces registered in \sys (Tables~\ref{tab:app-builtins-core} and~\ref{tab:app-builtins-stream}). All interface signatures use the kernel's typed \texttt{ValueType} system (\texttt{Object}, \texttt{U64}, \texttt{I64}, \texttt{Text}, \texttt{Bytes}, \texttt{Bool}).

\para{Unified activity lifecycle and wait conditions.}
Every executing workload in \sys runs as an activity transitioning through five states: \texttt{Created}, \texttt{Ready}, \texttt{Running \{ cpu \}}, \texttt{Waiting(WaitCondition)}, and \texttt{Ended(EndState)} (with \texttt{Completed}, \texttt{Failed}, or \texttt{Cancelled}). Whenever an activity enters \texttt{Waiting}, it saves a compact owned \texttt{ResumeState} and releases both its CPU core and its borrowed execution stack back to the per-core pool. Table~\ref{tab:app-activity} enumerates all ten \texttt{WaitCondition} variants and all three \texttt{ResumeState} representations defined by the activity subsystem.

\begin{table}[t]
\centering
\scriptsize
\setlength{\tabcolsep}{3pt}
\begin{tabularx}{\columnwidth}{@{}p{0.34\columnwidth}>{\raggedright\arraybackslash}X@{}}
\toprule
\textbf{Variant} & \textbf{Triggering condition and wake path} \\
\midrule
\multicolumn{2}{@{}l}{\emph{\texttt{WaitCondition} variants (release core and stack while waiting)}} \\
\texttt{Event \{ subscription \}} & Subscribed event delivered to inbox. \\
\texttt{EventSources(wait)} & Multi-source event barrier ready. \\
\texttt{Activity(child)} & Child activity ends (\texttt{wait4}, sub-stream join). \\
\texttt{BorrowReleased \{ obj, holder \}} & Exclusive region lease released by holder. \\
\texttt{Model(request)} & Streaming LLM response completes or fails. \\
\texttt{Timer \{ deadline\_ns \}} & Monotonic kernel timer reaches deadline. \\
\texttt{InterfaceReply(req)} & Peer agent replies via \texttt{stream.reply*}. \\
\texttt{Code \{ flow, edge \}} & Unfilled exit populated via \texttt{stream.edit}. \\
\texttt{Binding \{ env, name \}} & Open region/interface bound via \texttt{env.bind}. \\
\texttt{StreamFault \{ activity \}} & Agent invokes \texttt{stream.repair*}. \\
\midrule
\multicolumn{2}{@{}l}{\emph{\texttt{ResumeState} variants (owned continuation without resident stack)}} \\
\texttt{System \{ step, saved \}} & Rust system agent step index and serialized state. \\
\texttt{Stream \{ frag, pc, frame \}} & Fragment hash, instruction index, 192\,B register frame. \\
\texttt{Linux \{ pc, registers \}} & Ring-3 user RIP and saved x86-64 register set. \\
\bottomrule
\end{tabularx}
\caption{Unified kernel \texttt{WaitCondition} and \texttt{ResumeState} variants in the activity subsystem.}
\label{tab:app-activity}
\end{table}

\para{Built-in kernel interface catalog.}
Table~\ref{tab:app-builtins-core} lists all kernel interfaces for agents, contexts, events, core services, and environments. Table~\ref{tab:app-builtins-stream} lists all interfaces for program streams, live observations, trial forks, and ring-3 Linux invocation. Every interface registered here is exposed directly through an agent's environment binding table, so both native fragments (via \texttt{call interface}) and cloud language models (via generated JSON tool schemas) invoke the same operations.

\begin{table*}[p]
\centering
\scriptsize
\renewcommand{\arraystretch}{0.88}
\setlength{\tabcolsep}{4pt}
\begin{tabularx}{\textwidth}{@{}p{0.19\textwidth}p{0.26\textwidth}p{0.09\textwidth}>{\raggedright\arraybackslash}X@{}}
\toprule
\textbf{Interface} & \textbf{Parameters} & \textbf{Returns} & \textbf{Semantics} \\
\midrule
\multicolumn{4}{@{}l}{\emph{Agents, contexts, events, and core services}} \\
\texttt{agent.create} & \texttt{(prog, ver, ctx, env)} & \texttt{(Object)} & Create a long-lived agent bound to a program, context, and environment. \\
\texttt{agent.fork} & \texttt{(agent)} & \texttt{(Object)} & Fork child agent with new identity, forked environment, COW context, and fresh subscriptions. \\
\texttt{agent.delete} & \texttt{(agent)} & \texttt{()} & Delete an agent and release its identity metadata and subscriptions. \\
\texttt{agent.send} & \texttt{(target, text)} & \texttt{(Object)} & Deliver a message event to a target agent's inbox, returning the event ID. \\
\texttt{context.fork} & \texttt{(context)} & \texttt{(Object)} & Create a copy-on-write child context sharing all sealed prefix segments by reference. \\
\texttt{event.publish} & \texttt{(kind, payload)} & \texttt{(Object)} & Publish a structured event into the kernel-wide subscription index. \\
\texttt{clock.now} & \texttt{()} & \texttt{(U64)} & Fast word-call returning monotonic kernel timestamp in nanoseconds. \\
\texttt{object.read} & \texttt{(object)} & \texttt{(Bytes)} & Read raw bytes of an accessible kernel object from state storage. \\
\texttt{console.write} & \texttt{(text)} & \texttt{()} & Emit diagnostic text to the kernel console stream. \\
\midrule
\multicolumn{4}{@{}l}{\emph{Environments and memory regions}} \\
\texttt{env.create} & \texttt{()} & \texttt{(Object)} & Create an environment pre-populated with built-in tools (caller receives miss faults). \\
\texttt{env.list} & \texttt{(env)} & \texttt{(Text)} & Return JSON array of bindings by slot (name, kind, open flag, path, signature, docs). \\
\texttt{env.declare} & \texttt{(env, name, kind, path)} & \texttt{(U64)} & Declare an open \texttt{region} or \texttt{interface} slot (optional VFS path), returning its slot index. \\
\texttt{env.resolve} & \texttt{(env, name)} & \texttt{(Text)} & Return JSON metadata for one named binding, including whether it is currently open. \\
\texttt{env.bind} & \texttt{(env, name, target\_json)} & \texttt{()} & Bind or rebind a declared name to \texttt{region}, \texttt{new\_region}, \texttt{alias}, \texttt{stream}, or \texttt{agent}. \\
\texttt{env.unbind} & \texttt{(env, name)} & \texttt{()} & Remove a binding and VFS path (active fragments keep entry bindings until next boundary). \\
\texttt{env.region.create} & \texttt{(length)} & \texttt{(Object)} & Allocate a zero-initialized region object of \texttt{length} bytes. \\
\texttt{env.region.read} & \texttt{(env, name, off, len)} & \texttt{(Bytes)} & Read \texttt{len} bytes at byte offset \texttt{off} from a bound region. \\
\texttt{env.region.write} & \texttt{(env, name, off, data)} & \texttt{()} & Write bytes into a bound region (writes target private copy in \texttt{trial} mode). \\
\texttt{env.fork} & \texttt{(env, mode)} & \texttt{(Object)} & Clone active bindings in \texttt{shared} (shared regions) or \texttt{trial} (COW private regions) mode. \\
\texttt{env.save} & \texttt{(env)} & \texttt{(U64)} & Pin a lightweight snapshot of active bindings and interface docs, returning a handle. \\
\texttt{env.restore} & \texttt{(env, handle)} & \texttt{(Object)} & Instantiate a fresh independent environment from a saved snapshot handle. \\
\texttt{env.release\_save} & \texttt{(env, handle)} & \texttt{()} & Release a saved snapshot handle so old table entries can be reclaimed. \\
\texttt{env.destroy} & \texttt{(env)} & \texttt{()} & Destroy an environment, its private trial regions, and its default miss subscription. \\
\bottomrule
\end{tabularx}
\caption{Registered kernel interfaces for agents, contexts, events, core services, and environments.}
\label{tab:app-builtins-core}
\end{table*}

\begin{table*}[p]
\centering
\scriptsize
\renewcommand{\arraystretch}{0.88}
\setlength{\tabcolsep}{4pt}
\begin{tabularx}{\textwidth}{@{}p{0.19\textwidth}p{0.27\textwidth}p{0.10\textwidth}>{\raggedright\arraybackslash}X@{}}
\toprule
\textbf{Interface} & \textbf{Parameters} & \textbf{Returns} & \textbf{Semantics} \\
\midrule
\multicolumn{4}{@{}l}{\emph{Program streams, live edits, observations, and trials}} \\
\texttt{stream.isa} & \texttt{()} & \texttt{(Text)} & Return the complete Stream ISA v0 quick-reference document and examples. \\
\texttt{stream.submit} & \texttt{(env, text)} & \texttt{(Bytes)} & Verify and copy-and-patch translate fragment source, returning 32-byte SHA-256 hash. \\
\texttt{stream.create} & \texttt{(entry\_hash, env)} & \texttt{(Object)} & Create a program stream from an entry hash (or empty bytes for an open entry exit~0). \\
\texttt{stream.start} & \texttt{(flow, env)} & \texttt{(Object)} & Launch an activity executing \texttt{flow} inside \texttt{env}, returning the child activity ID. \\
\texttt{stream.edit} & \texttt{(flow, frag, exit, op, tgt)} & \texttt{()} & Apply \texttt{append}, \texttt{replace}, \texttt{redirect}, \texttt{insert}, or \texttt{disconnect} to an edge entry. \\
\texttt{stream.describe} & \texttt{(activity)} & \texttt{(Text)} & Inspect a paused activity's suspension reason, position, and repair arguments. \\
\texttt{stream.frame.read} & \texttt{(activity)} & \texttt{(Bytes)} & Read the 192-byte boundary frame (\texttt{r8}--\texttt{r15} little-endian, then \texttt{xmm0}--\texttt{xmm7}). \\
\texttt{stream.frame.write} & \texttt{(activity, frame)} & \texttt{()} & Replace the 192-byte boundary frame of a paused activity prior to resuming. \\
\texttt{stream.region.read} & \texttt{(act, name, off, len)} & \texttt{(Bytes)} & Read region bytes from a paused stream activity's active environment. \\
\texttt{stream.region.write} & \texttt{(act, name, off, data)} & \texttt{()} & Patch region bytes in a paused stream activity's active environment. \\
\texttt{stream.repair} & \texttt{(activity)} & \texttt{()} & Retry the faulting instruction after frame or region repair. \\
\texttt{stream.repair.at} & \texttt{(activity, entry\_hash)} & \texttt{()} & Resume a faulted activity with its saved frame from a replacement fragment hash. \\
\texttt{stream.end} & \texttt{(activity)} & \texttt{()} & Cancel a paused program-stream activity. \\
\texttt{stream.reply} & \texttt{(act, req, u64)} & \texttt{()} & Deliver a single \texttt{u64} reply to an activity waiting on an agent-backed interface call. \\
\texttt{stream.reply.values} & \texttt{(act, req, json)} & \texttt{()} & Deliver typed multi-value or empty reply list to an activity waiting on an interface call. \\
\texttt{stream.observe} & \texttt{(flow, id, frag, exit, kind, idx)} & \texttt{()} & Attach a register or vector capture point to a fragment exit edge. \\
\texttt{stream.observe.region} & \texttt{(flow, id, frag, exit, name, off, len)} & \texttt{()} & Attach a region byte-range capture point to a fragment exit edge. \\
\texttt{stream.unobserve} & \texttt{(flow, id)} & \texttt{()} & Remove an observation point from a program stream. \\
\texttt{stream.trial.fork} & \texttt{(activity)} & \texttt{(Obj,Obj,Obj)} & Fork a copy-on-write trial from a boundary, returning \texttt{(trial\_flow, trial\_env, trial\_act)}. \\
\texttt{stream.trial.commit} & \texttt{(t\_flow, t\_env, t\_act, main)} & \texttt{()} & Commit verified edge updates from a trial atomically to the main stream. \\
\texttt{stream.trial.discard} & \texttt{(t\_flow, t\_env, t\_act)} & \texttt{()} & Terminate and reclaim a trial's stream, activity state, and private environment. \\
\midrule
\multicolumn{4}{@{}l}{\emph{Ring-3 Linux compatibility harness interfaces}} \\
\texttt{linux.run} & \texttt{(env, argv, ...)} & \texttt{(Object)} & Launch a ring-3 Linux ELF binary as an activity inside \texttt{env} (with miss faults enabled). \\
\texttt{linux.run\_closed} & \texttt{(env, argv, ...)} & \texttt{(Object)} & Launch a Linux binary with closed bindings (missing paths return POSIX \texttt{ENOENT}). \\
\texttt{linux.deny\_path} & \texttt{(env, path)} & \texttt{()} & Explicitly deny a pending missing-path lookup so the suspended syscall returns an error. \\
\bottomrule
\end{tabularx}
\caption{Registered kernel interfaces for program streams, live observations, trial forks, and ring-3 Linux compatibility.}
\label{tab:app-builtins-stream}
\end{table*}

\FloatBarrier

\section{Stream ISA Specification and x86-64 ABI}
\label{app:isa}

This appendix specifies Stream ISA v0, its linear verification and software fault isolation (SFI) rules, its x86-64 System V AMD64 entry/return convention, and two complete verified fragment examples.

\subsection{Text Format, Registers, and Instruction Set}

A stream fragment is UTF-8 assembly text identified by the SHA-256 hash of its raw bytes. Declarations appear before all labels and instructions: exactly one \texttt{.entry <label>} marking instruction~0, zero or more \texttt{.exit <name>} declarations allocating sequential edge-table slots from~0 (initially open), and \texttt{.interface <name> (<param types>) -> (<return types>)} declarations with explicit parentheses (empty list \texttt{()}). Region names are introduced implicitly by memory operands. Blank lines and \texttt{\#} end-of-line comments are ignored.

Fragments operate on 16 architectural registers carried across fragment boundaries in a 192-byte zero-initialized boundary frame: eight 64-bit general-purpose registers \texttt{r8}--\texttt{r15} (bytes 0--63) and eight 128-bit vector registers \texttt{xmm0}--\texttt{xmm7} (bytes 64--191). All other x86-64 registers, the hardware stack pointer (\texttt{rsp}), and control flags belong exclusively to trusted kernel code. Table~\ref{tab:app-isa} lists the complete Stream ISA v0 instruction set, where \texttt{G} denotes \texttt{r8}--\texttt{r15}, \texttt{V} denotes \texttt{G} or an integer immediate (64-bit unsigned or signed \texttt{i64}), \texttt{X} denotes \texttt{xmm0}--\texttt{xmm7}, and \texttt{M} denotes \texttt{[region + offset]} with an unsigned constant or \texttt{G} byte offset (\texttt{[region]} abbreviates \texttt{[region + 0]}). All memory operations are little-endian.

\begin{table*}[t]
\centering
\scriptsize
\setlength{\tabcolsep}{4pt}
\begin{tabularx}{\textwidth}{@{}p{0.18\textwidth}p{0.34\textwidth}>{\raggedright\arraybackslash}X@{}}
\toprule
\textbf{Category} & \textbf{Syntax} & \textbf{Semantics and guard rules} \\
\midrule
Integer data & \texttt{mov G, G|imm|M}, \texttt{mov M, G} & 64-bit copy (memory width 8 bytes). \\
Byte data & \texttt{movb G, M}, \texttt{movb M, G} & Load 1 byte zero-extended to 64 bits, or store low 8 bits of \texttt{G}. \\
Arithmetic & \texttt{add/sub/imul G, V}, \texttt{div G, V} & Wrap-around 64-bit math. Unsigned \texttt{div} writes quotient to \texttt{G} and faults before write-back if divisor is zero. \\
Bitwise \& shifts & \texttt{and/or/xor G, V}, \texttt{shl|sal/shr/sar G, V} & 64-bit bitwise operations and shifts (shift count masked to low 6 bits). \\
Address math & \texttt{lea G, [base + idx*scale + disp]} & Pure 64-bit integer offset math (\texttt{scale} $\in \{1,2,4,8\}$, signed \texttt{i32} \texttt{disp}) with no dereference or raw host pointers. \\
SSE2 scalar FP & \texttt{movsd X, M}, \texttt{movsd M, X}, \texttt{addsd/subsd/mulsd X, X} & Low 64-bit IEEE-754 binary64 (round-to-nearest-even, exceptions masked, subnormals preserved, loads zero upper 64 bits). \\
128-bit SIMD & \texttt{movdqu X, X|M}, \texttt{movdqu M, X}, \texttt{paddq/pxor X, X} & Unaligned 16-byte vector load/store, two-lane 64-bit modular add, 128-bit XOR. \\
Atomics (SC) & \texttt{xadd M, G}, \texttt{xchg M, G}, \texttt{cmpxchg M, expG, newG} & Sequentially consistent 64-bit read-modify-write requiring 8-byte alignment (faults without write-back if misaligned). \\
Compare \& branch & \texttt{cmp/test G, V}, \texttt{je/jne/jb/jae/jl/jge lbl}, \texttt{jmp lbl} & Local jumps inside the fragment only. Conditional jump must immediately follow \texttt{cmp}/\texttt{test} with no intervening label. \\
Stream transfers & \texttt{exit e}, \texttt{call.edge tgt, cont}, \texttt{ret} & Transfer via edge table. \texttt{call.edge} pushes \texttt{(frag\_hash, cont)} onto activity call stack (max depth 64), and \texttt{ret} pops or returns results. \\
Interface calls & \texttt{call name (G, ...) -> (G, ...)} & Environment-resolved call with \texttt{u64}/\texttt{i64} register values, distinct result registers, and all other registers preserved. \\
\bottomrule
\end{tabularx}
\caption{Complete Stream ISA v0 instruction set.}
\label{tab:app-isa}
\end{table*}

\subsection{Linear Verification and SFI Bounds Rules}

Fragment installation performs a single linear verification and copy-and-patch translation pass enforcing seven invariants:
\begin{enumerate}
\item \emph{Total syntax and operand validation}: every instruction, including unreachable instructions, must have valid opcodes, register classes, address forms, and immediate widths.
\item \emph{Structured intra-fragment control flow}: \texttt{.entry} targets instruction~0, and every branch target resolves to a local label. Conditional branches must immediately follow \texttt{cmp} or \texttt{test} with no intervening label (flags do not cross boundaries). The final instruction must be \texttt{jmp}, \texttt{exit}, \texttt{call.edge}, or \texttt{ret}, and at least one exit or return must be reachable from entry.
\item \emph{Exit coverage}: every referenced exit is declared, and every declared exit is referenced at least once.
\item \emph{Environment preflight}: all region and interface names are checked against the binding table. Kind or signature conflicts reject submission, while missing names are atomically registered as open entries only after the entire fragment passes preflight.
\item \emph{Static constant bounds}: constant offsets satisfy \texttt{offset + width} without \texttt{u64} overflow. When the target region is bound at submission or boundary entry, constant accesses within bounds are proven statically and mapped directly to a verified sub-range descriptor. If a later rebind shortens a region below the required sub-range, the descriptor is marked out-of-bounds and traps upon access.
\item \emph{Dynamic SFI bounds and atomic alignment}: register-offset accesses execute two unsigned checks before address formation: \texttt{length >= width} and \texttt{offset <= length - width}. Atomic instructions additionally check 8-byte alignment of the effective address. A failing store writes zero bytes.
\item \emph{Back-edge preemption checkpoints}: every jump whose target instruction index is $\le$ its own index is marked as a checkpoint. Taking that back-edge tests the byte pointed to by \texttt{RDX}, and if non-zero, the fragment saves all 16 registers to the boundary frame and yields to the scheduler with resume PC set to the branch target.
\end{enumerate}

\subsection{x86-64 Entry Convention and Stop Classes}

Trusted base code invokes a translated fragment's entry or resume offset using the System V AMD64 calling convention with SSE2 enabled and MXCSR configured to mask floating-point exceptions. Three trusted arguments enter in registers: \texttt{RDI} holds the 192-byte boundary-frame pointer, \texttt{RSI} holds an array of 16-byte view descriptors (one per memory site in text order, each containing \texttt{(base\_ptr, byte\_len)}, where \texttt{(0, 0)} encodes an open region and \texttt{(0, 1)} encodes a statically out-of-bounds constant site after a shortening rebind), and \texttt{RDX} points to the kernel yield flag byte. Scratch registers \texttt{RAX}, \texttt{RCX}, and \texttt{RDX} are used internally by emitted stencils. Every exit or trap path stores \texttt{r8}--\texttt{r15} and \texttt{xmm0}--\texttt{xmm7} back to \texttt{[RDI]} and returns a 64-bit status word in \texttt{RAX}, whose upper 32 bits identify the stop class and lower 32 bits carry the exit index or instruction PC (Table~\ref{tab:app-abi}). Code pages switch to W\^{}X read-execute after emission, and because stencils embed no environment IDs, raw object addresses, or edge targets, translated machine code is reused across environments solely by fragment hash.

\begin{table}[t]
\centering
\scriptsize
\setlength{\tabcolsep}{4pt}
\begin{tabularx}{\columnwidth}{@{}rll>{\raggedright\arraybackslash}X@{}}
\toprule
\textbf{\texttt{RAX[63:32]}} & \textbf{Stop class} & \textbf{\texttt{RAX[31:0]}} & \textbf{Kernel action} \\
\midrule
0 & \texttt{exit} & exit index & Look up edge table and jump or fault code-missing. \\
1 & \texttt{call.edge} & inst.\ PC & Push continuation and jump to callee exit. \\
2 & \texttt{ret} & inst.\ PC & Pop call stack or return interface/activity. \\
3 & \texttt{call} & inst.\ PC & Dispatch interface or fault environment-missing. \\
4 & \texttt{yield} & target PC & Save resume PC and yield CPU core. \\
5 & open region & inst.\ PC & Suspend on \texttt{WaitCondition::Binding}. \\
6 & bounds fault & inst.\ PC & Suspend and emit \texttt{stream.fault}. \\
7 & divide by 0 & inst.\ PC & Suspend before write-back and emit fault. \\
8 & misaligned & inst.\ PC & Suspend atomic fault before write-back. \\
9 & write trace & inst.\ PC & Record dirty page for runtime tracking. \\
10 & exit trace & inst.\ PC & Record exit observation before transfer. \\
\bottomrule
\end{tabularx}
\caption{x86-64 return status encoding (\texttt{RAX}) from translated stream fragments back to the kernel runtime.}
\label{tab:app-abi}
\end{table}

\subsection{Verified Stream ISA Examples}

Figure~\ref{fig:app-isa-examples} presents two verified Stream ISA examples from the kernel specification: a byte-wise ASCII parser and formatter demonstrating \texttt{movb}, \texttt{div}, and an internal loop, followed by a caller/callee pair demonstrating typed cross-stream interface invocation.

\begin{figure}[t]
\begin{lstlisting}[language={}]
# Example 1: Parse 2 ASCII digits in [input], format to [output]
.entry decimal
decimal:
    mov r8, 0
    mov r9, 0
digit:
    movb r10, [input + r9]
    sub r10, 48
    imul r8, 10
    add r8, r10
    add r9, 1
    cmp r9, 2
    jb digit                  # preemption checkpoint
    mov r9, r8
    div r9, 10                # tens digit in r9
    mov r10, r9
    imul r10, 10
    mov r11, r8
    sub r11, r10              # ones digit in r11
    add r9, 48
    add r11, 48
    movb [output + 0], r9
    movb [output + 1], r11
    ret

# Example 2: Caller invokes stream-backed interface "double"
.entry caller
.interface double (u64) -> (u64)
.exit done
caller:
    mov r8, 21
    call double (r8) -> (r10) # r8 stays 21; r10 receives 42
    exit done

.entry double_impl            # Bound to "double" via env.bind
double_impl:
    add r8, r8
    ret
\end{lstlisting}
\caption{Verified Stream ISA v0 examples: (top) byte-level ASCII parsing and formatting over bound regions, and (bottom) typed interface invocation across two program streams.}
\label{fig:app-isa-examples}
\end{figure}

\FloatBarrier

\section{Context Prefix Sharing and Minimal Ring-3 Linux Compatibility}
\label{app:internals}

This appendix details two supporting kernel subsystems summarized in \S\ref{sec:agents}, \S\ref{sec:env}, and \S\ref{sec:impl}: prefix-aligned conversation context management together with kernel model I/O, and the minimal ring-3 Linux compatibility domain.

\subsection{Context Prefix Sharing and Prompt-Cache Alignment}

\para{Manifest structure and copy-on-write branching.}
In the context subsystem, each conversation context is stored as an ordered manifest consisting of a list of immutable \emph{sealed} segments for completed turns and one mutable \emph{open} tail segment for the active turn. Each segment has a \texttt{SegmentKind} (\texttt{System}, \texttt{User}, \texttt{Model}, \texttt{Tool}, or \texttt{Reference}) and carries typed \texttt{Part} payloads (\texttt{Text}, \texttt{Bytes}, or \texttt{Object(ObjectId)}). When a turn finishes, the kernel serializes the open tail and stores it as a content-addressed block in state storage keyed by its SHA-256 \texttt{ContentHash}. Calling \texttt{context.fork} or \texttt{agent.fork} duplicates only the compact manifest vector of sealed hashes and creates a fresh empty open tail, achieving zero-copy sharing of the entire prior history. An in-kernel \texttt{SealedCache} memoizes decoded immutable segments across concurrent readers so forked siblings avoid repeated object-store reads and deserialization.

\para{Wire encoding cache and \texttt{prompt\_cache\_key}.}
Kernel model I/O constructs OpenAI-compatible JSON chat requests directly from the context manifest without materializing raw strings twice. An \texttt{EncodedSegments} cache stores pre-serialized wire JSON (\texttt{Arc<RawValue>}) keyed by \texttt{(ContentHash, portable\_mode)}, bounded by both byte and entry limits with FIFO eviction while active readers retain immutable handles. A companion 16-entry ring cache memoizes encoded JSON tool declarations derived directly from the environment's bound interfaces, preserving exact parameter order, types, and text descriptions so tool headers stay byte-identical across calls.

To keep remote LLM prefix caches warm across forked agents, model I/O inspects the leading sealed segment \texttt{S0} of the manifest and derives \texttt{prompt\_cache\_key} as the lowercase hexadecimal digest of $\mathrm{SHA256}(\text{model\_name} \parallel \text{S0.hash})$. Forked workers that share \texttt{S0} automatically emit identical cache keys and byte-identical leading messages and tool declarations, maximizing remote prefix-cache reuse without application-level coordination.

\para{Prefix-preserving budget trimming.}
When a conversation's estimated token count exceeds the request budget, \texttt{ContextService} constructs a \texttt{BudgetedView} that minimizes prompt-cache invalidation. First, segments marked \texttt{protected()} are never evicted: specifically, all \texttt{SegmentKind::User} segments and any segment carrying a live typed \texttt{Part::Object} reference. Second, given a \texttt{cached\_prefix} boundary index $p$, eviction scans indices in order $[p, n)$ first, dropping older unprotected segments \emph{after} the shared cached prefix so bytes $0 \dots p-1$ remain untouched. Only if total tokens still exceed budget after scanning $[p, n)$ does eviction walk backward through $[0, p)$ from $p-1$ down to~$0$.

\para{Connection pooling and streaming SSE.}
All outbound model requests traverse an in-kernel HTTP/1.1 client layered on \texttt{smoltcp} and \texttt{rustls}. The scheduler pools persistent keep-alive TLS connections per endpoint across all agents, avoiding per-turn TCP/TLS handshakes (on the 10,000-agent trace, pooling reduces 27,000 calls to 259 TLS connections). Response chunks are parsed incrementally via a streaming Server-Sent Events (SSE) state machine while the calling activity remains suspended on \texttt{WaitCondition::Model}, releasing its CPU core and execution stack throughout network wait.

\subsection{Minimal Ring-3 Linux Compatibility Domain}

\para{ELF loading and lazy memory windows.}
When an agent launches a legacy Linux tool via \texttt{linux.run}, the ring-3 Linux compatibility subsystem (19.2K LoC, compiled with \texttt{\#![forbid(unsafe\_code)]}) loads static (\texttt{ET\_EXEC}) or position-independent (\texttt{ET\_DYN}) x86-64 ELF images directly from objects bound in the agent's environment. If an executable declares a \texttt{PT\_INTERP} dynamic linker path, the loader imports that interpreter from the same environment file view (rejecting malformed or nested interpreters) and initializes the Linux auxiliary vector and user stack. Executable (\texttt{RX}) and data segments map lazily through \texttt{PageWindow} descriptors backed by immutable object pages. On initial instruction fetch, fault handlers seal aligned \texttt{RX} pages under W\^{}X protection so read-only code pages are shared safely across concurrent Linux activities, while private data writes trigger copy-on-write page allocation.

\para{Binding-table VFS projection and missing-resource faults.}
The compatibility domain projects the launching agent's environment binding table directly into a POSIX path tree without mounting a separate Linux root filesystem image. Any region declared with an absolute path appears as a regular file, and default scratch directories (\texttt{/tmp}, \texttt{/dev}, \texttt{/dev/shm}) are provisioned automatically when absent. When a Linux binary issues \texttt{openat}, \texttt{stat}/\texttt{newfstatat}, or \texttt{execve} against an unbound path, missing command, or missing Python/shared library module under open mode (\texttt{linux.run}), the compatibility domain suspends the Linux activity on \texttt{WaitCondition::Binding} and raises the same \fault{environment-missing} fault event used by native streams. The owning agent can inspect the missing path, bind a region or tool via \texttt{env.bind} (or explicitly deny it via \texttt{linux.deny\_path}), and the suspended syscall retries in place without terminating the Linux process.

\para{Activity integration and implemented syscalls.}
Every Linux process or thread created by \texttt{fork}, \texttt{vfork}, \texttt{clone}, or \texttt{clone3} is backed by an \sys activity with a \texttt{ResumeState::Linux} continuation. Blocking Linux syscalls integrate directly into the kernel wait graph: \texttt{wait4} blocks on \texttt{WaitCondition::Activity}, region lease conflicts block on \texttt{WaitCondition::BorrowReleased}, and timers (\texttt{nanosleep}, \texttt{clock\_nanosleep}) block on \texttt{WaitCondition::Timer}. Table~\ref{tab:app-syscalls} lists all 125 x86-64 Linux system calls implemented by the compatibility domain.

\begin{table*}[t]
\centering
\scriptsize
\setlength{\tabcolsep}{4pt}
\begin{tabularx}{\textwidth}{@{}p{0.20\textwidth}r>{\raggedright\arraybackslash}X@{}}
\toprule
\textbf{Subsystem} & \textbf{Count} & \textbf{Implemented x86-64 Linux system calls} \\
\midrule
File, directory, \& metadata I/O & 54 & \texttt{read}, \texttt{write}, \texttt{open}, \texttt{openat}, \texttt{close}, \texttt{close\_range}, \texttt{stat}, \texttt{fstat}, \texttt{lstat}, \texttt{newfstatat}, \texttt{statx}, \texttt{statfs}, \texttt{lseek}, \texttt{pread64}, \texttt{pwrite64}, \texttt{readv}, \texttt{writev}, \texttt{sendfile}, \texttt{access}, \texttt{faccessat}, \texttt{dup}, \texttt{dup2}, \texttt{dup3}, \texttt{fcntl}, \texttt{flock}, \texttt{ioctl}, \texttt{fsync}, \texttt{fdatasync}, \texttt{truncate}, \texttt{ftruncate}, \texttt{getcwd}, \texttt{chdir}, \texttt{rename}, \texttt{renameat}, \texttt{mkdir}, \texttt{mkdirat}, \texttt{rmdir}, \texttt{link}, \texttt{linkat}, \texttt{unlink}, \texttt{unlinkat}, \texttt{symlink}, \texttt{symlinkat}, \texttt{readlink}, \texttt{readlinkat}, \texttt{chmod}, \texttt{fchmod}, \texttt{fchmodat}, \texttt{umask}, \texttt{getdents64}, \texttt{fadvise64}, \texttt{listxattr}, \texttt{llistxattr}, \texttt{flistxattr} \\
\addlinespace[2pt]
Virtual memory \& synchronization & 10 & \texttt{mmap}, \texttt{mprotect}, \texttt{munmap}, \texttt{brk}, \texttt{msync}, \texttt{mincore}, \texttt{madvise}, \texttt{futex}, \texttt{set\_robust\_list}, \texttt{rseq} \\
\addlinespace[2pt]
Process, thread, \& scheduling & 27 & \texttt{clone}, \texttt{clone3}, \texttt{fork}, \texttt{vfork}, \texttt{execve}, \texttt{exit}, \texttt{exit\_group}, \texttt{wait4}, \texttt{getpid}, \texttt{getppid}, \texttt{gettid}, \texttt{set\_tid\_address}, \texttt{getuid}, \texttt{geteuid}, \texttt{setuid}, \texttt{setresuid}, \texttt{getgid}, \texttt{getegid}, \texttt{setgid}, \texttt{setresgid}, \texttt{getgroups}, \texttt{setpgid}, \texttt{prctl}, \texttt{arch\_prctl}, \texttt{sched\_yield}, \texttt{sched\_setaffinity}, \texttt{sched\_getaffinity} \\
\addlinespace[2pt]
Signals & 7 & \texttt{rt\_sigaction}, \texttt{rt\_sigprocmask}, \texttt{rt\_sigreturn}, \texttt{rt\_sigsuspend}, \texttt{sigaltstack}, \texttt{kill}, \texttt{tgkill} \\
\addlinespace[2pt]
Pipes, sockets, \& polling & 11 & \texttt{pipe}, \texttt{pipe2}, \texttt{socketpair}, \texttt{sendto}, \texttt{recvfrom}, \texttt{sendmsg}, \texttt{recvmsg}, \texttt{poll}, \texttt{ppoll}, \texttt{select}, \texttt{pselect6} \\
\addlinespace[2pt]
Time, limits, \& system info & 16 & \texttt{nanosleep}, \texttt{clock\_nanosleep}, \texttt{clock\_gettime}, \texttt{clock\_getres}, \texttt{gettimeofday}, \texttt{time}, \texttt{utime}, \texttt{utimes}, \texttt{utimensat}, \texttt{uname}, \texttt{sysinfo}, \texttt{getrlimit}, \texttt{prlimit64}, \texttt{getrusage}, \texttt{getcpu}, \texttt{getrandom} \\
\midrule
\textbf{Total} & \textbf{125} & Complete syscall surface supporting Python~3, POSIX shells, \texttt{jq}, GCC/gfortran, and Coq in Terminal-Bench. \\
\bottomrule
\end{tabularx}
\caption{Taxonomy of all 125 x86-64 Linux system calls implemented in \sys's ring-3 compatibility domain.}
\label{tab:app-syscalls}
\end{table*}

\FloatBarrier

\section{Full Evaluation Configuration and Results}
\label{app:eval}

This appendix provides the detailed experimental topology, baseline configurations, and complete numerical tables backing \S\ref{sec:eval}.

\subsection{Platform, Guest Sizing, and Baseline Details}

Primary end-to-end, trace-replay, and mechanism experiments run on a dedicated Intel Core Ultra~9 285K machine (24 logical CPUs, 125\,GB RAM, Linux~7.0). Matched on/off isolation ablations for subscription indexing, context construction, and 128-way Terminal-Bench model I/O pooling run on a dedicated Intel Core i9-14900K machine (32 logical CPUs, Linux~6.8) under identical QEMU/KVM settings, with both runs in each ablation sharing the same pinned cores. Workload groups are pinned to isolated dedicated CPU cores so host OS daemons and model stubs do not interfere with guest or baseline measurements. \sys boots under QEMU/KVM with 8 vCPUs (2--8 vCPUs in multicore scaling sweeps), virtio-net, and virtio-blk swap. Guest memory is set to 1\,GB for standard trace replay, 8\,GB for 1,000- and 1,723-agent expanded-memory VM comparisons, and 32\,GB for 10,000-agent expanded-memory comparisons and 128-way Terminal-Bench replay. Host CPU is accounted via \texttt{wait4} (for QEMU process trees) and dedicated cgroup~v2 CPU counters (for multi-process Linux baselines), with peak host RSS sampled continuously across the entire workload window.

\para{Model providers and replay stubs.}
End-to-end Terminal-Bench replay uses a local deterministic HTTP server emitting identical model replies and tool calls to all evaluated systems under either zero added delay or \emph{uniform latency} (40\,ms time-to-first-token plus 5\,ms per output token). Production trace replay uses a local trace server reproducing recorded latencies, token counts, and overlapping tool intervals from the busiest 15-minute window of the 24-hour trace (1,723 registered agents, 656 active agents, 1,229 turns, 8,640 model segments). We evaluate scales of 100, 1,000, 1,723, and 10,000 agents, plus 4$\times$ and 16$\times$ arrival-rate compression at 1,000 agents. Live model validation queries hosted DeepSeek \texttt{deepseek-v4-pro} at temperature~0 across all 37 Terminal-Bench tasks.

\para{Linux baselines.}
We evaluate five Linux baseline configurations: (1)~\emph{Codex} and \emph{Claude Code} running one unmodified CLI process per concurrent task or active agent inside bubblewrap namespaces with fresh subprocesses per tool step, (2)~\emph{Codex + ResPy} and \emph{Claude + ResPy}, attaching one persistent resident Python MCP interpreter per CLI to eliminate per-step Python startup, (3)~\emph{DeepSeek Harness} (\texttt{dsh}, Node~24) in bubblewrap for both Terminal-Bench (evaluated in the matched 32\,GB Linux VM at 1, 16, and 128 tasks, plus a separate supplementary 64\,GB Linux VM at 128 tasks under uniform latency) and trace replay (enforcing a 64\,GB host memory safety guard), (4)~\emph{Linux} \texttt{asyncio}, a consolidated single-process Python \texttt{asyncio} harness driving bubblewrap tool sandboxes, measured both inside a same-spec QEMU/KVM Linux VM (1, 8, and 32\,GB RAM) under byte-identical HTTP traffic and as an unvirtualized host cgroup~v2 lower bound, and (5)~\emph{Linux} \texttt{asyncio + sandbox}, keeping one persistent bubblewrap worker per active agent.

\subsection{Per-Task 128-Way Terminal-Bench Breakdown}

Table~\ref{tab:app-e1} and Table~\ref{tab:app-e1-none} report per-task 128-way replay completion time, host CPU, and peak host RSS across our 37-task Terminal-Bench suite for tasks that finished within the batch timeout under uniform model latency and zero model delay (ring-3 Linux compatibility on \sys). Tasks where all five 32\,GB baselines completed within the batch window form the common-task medians plotted in Figure~\ref{fig:e2e}. Two task groups stand out clearly: on short, tool-heavy tasks (\texttt{countdown-game}, \texttt{hello-world}, \texttt{log-summary}, \texttt{aimo-airline-departures}, \texttt{constraints-scheduling}, \texttt{flood-monitoring-basic}, \texttt{heterogeneous-dates}), \sys cuts both completion time and host CPU sharply (finishing fastest of all five 32\,GB systems on over half of the common zero-delay tasks), whereas on compute-intensive ELF binary tasks (\texttt{prove-plus-comm} running Coq, \texttt{distribution-search}, \texttt{jq-data-processing}, \texttt{parallelize-compute-squares}), compatibility-layer trap and fault translation adds wall-time overhead relative to the Linux guest while still reducing host RSS on every single task. Table~\ref{tab:modeb} in \S\ref{sec:eval-e2e} shows how executing tasks natively as program streams removes that compatibility overhead.

\para{Separate 32\,GB and 64\,GB \texttt{dsh} summary.}
Inside the matched 32\,GB Linux VM, \texttt{dsh} completes 1- and 16-way Terminal-Bench replay across all 37 tasks (timing-verified after host-interference and offline replay checks: 28/37 at 1-way zero delay with medians 2.28\,s replay wall, 7.89\,s CPU, 1.44\,GB RSS; 31/37 at 1-way uniform with 11.63\,s, 9.09\,s, 1.42\,GB; 36/37 at 16-way zero delay with 10.33\,s, 118.98\,s, 6.24\,GB; and 36/37 at 16-way uniform with 19.17\,s, 113.59\,s, 6.14\,GB). At 128-way uniform latency inside the 32\,GB VM, the \texttt{hello-world} qualification batch triggers 19 Linux kernel OOM kills with 0/128 completed lanes (32.01\,GB peak host RSS, 1,074.4\,s CPU, 424.5\,s aborted batch wall), so the remaining 36 tasks are not admitted at 32\,GB. In the separate supplementary 64\,GB Linux VM (128-way uniform latency, 900\,s arm limit), zero guest OOM kills occur across all 37 tasks: 34/37 tasks complete all 128 lanes and pass offline replay and timing verification (including all 20 tasks in Table~\ref{tab:app-e1}), while three long tasks (\texttt{classifier-debug}, \texttt{chem-property-targeting}, and \texttt{query-optimize}) hit the 900\,s arm timeout. Across all 34 verified 64\,GB runs, \texttt{dsh} posts medians of 49.4\,s replay wall time, 185.8\,s full batch wall time (including 128 Node~24 process launches), 1,196.6\,s host CPU, and 40.42\,GB peak host RSS (peaking at 46.23\,GB on \texttt{prove-plus-comm}).

\begin{table*}[t]
\centering
\scriptsize
\setlength{\tabcolsep}{2.2pt}
\begin{tabular}{@{}l|rrrrrr|rrrrrr|rrrr@{}}
\toprule
 & \multicolumn{6}{c|}{\textbf{Replay completion time (s)}} & \multicolumn{6}{c|}{\textbf{Host CPU time (s)}} & \multicolumn{4}{c}{\textbf{Peak RSS (GB)}} \\
\textbf{Task (128-way, uniform)} & \textbf{\sys} & \textbf{Codex} & \textbf{Cdx+R} & \textbf{Claude} & \textbf{Cld+R} & \textbf{\texttt{dsh}*} & \textbf{\sys} & \textbf{Codex} & \textbf{Cdx+R} & \textbf{Claude} & \textbf{Cld+R} & \textbf{\texttt{dsh}*} & \textbf{\sys} & \textbf{Codex} & \textbf{Claude} & \textbf{\texttt{dsh}*} \\
\midrule
\texttt{aimo-airline-departures} & \textbf{21.0} & 28.9 & 23.1 & 39.1 & 35.3 & 36.6 & \textbf{28.9} & 143.8 & 158.4 & 367.2 & 369.7 & 1057.7 & \textbf{1.03} & 6.05 & 13.79 & 37.82 \\
\texttt{cancel-async-tasks}$^\dagger$ & 131.3 & -- & 101.4 & -- & 122.0 & 146.7 & 979.9 & -- & 673.3 & -- & 985.4 & 2009.8 & 6.33 & -- & -- & 41.62 \\
\texttt{constraints-scheduling} & 18.6 & 18.1 & 13.8 & 34.4 & 21.8 & 32.1 & \textbf{94.0} & 143.4 & 152.0 & 361.4 & 366.6 & 1111.3 & \textbf{1.77} & 6.00 & 14.22 & 40.14 \\
\texttt{countdown-game} & \textbf{0.7} & 6.1 & 1.7 & 11.7 & 10.1 & 10.6 & \textbf{1.8} & 103.0 & 127.0 & 256.8 & 296.5 & 992.8 & \textbf{0.51} & 6.00 & 14.05 & 39.78 \\
\texttt{distribution-search} & 135.3 & 115.1 & 61.6 & 119.9 & 63.0 & 144.1 & 820.2 & 836.7 & 526.0 & 983.9 & 677.6 & 1890.7 & \textbf{6.03} & 11.07 & 17.33 & 40.09 \\
\texttt{fix-permissions} & 12.6 & 7.1 & 3.5 & 18.7 & 11.8 & 21.3 & \textbf{18.5} & 108.7 & 117.6 & 289.8 & 306.1 & 1044.9 & \textbf{0.85} & 6.12 & 13.66 & 39.67 \\
\texttt{flood-monitoring-basic} & \textbf{13.7} & 18.0 & 15.6 & 30.1 & 24.1 & 27.7 & \textbf{43.8} & 122.6 & 152.6 & 301.0 & 367.4 & 1058.0 & \textbf{1.82} & 6.12 & 14.20 & 41.02 \\
\texttt{gomoku-planner}$^\dagger$ & 118.9 & -- & 100.4 & -- & 100.2 & 118.5 & 718.9 & -- & 695.3 & -- & 870.4 & 1752.7 & 3.64 & -- & -- & 40.50 \\
\texttt{hello-world} & \textbf{1.0} & 8.6 & 2.4 & 20.1 & 11.8 & 15.4 & \textbf{2.4} & 116.0 & 111.5 & 279.0 & 302.8 & 1050.6 & \textbf{0.54} & 6.01 & 14.02 & 40.72 \\
\texttt{heterogeneous-dates} & 10.3 & 12.7 & 7.6 & 25.6 & 18.0 & 24.5 & \textbf{57.2} & 130.0 & 134.2 & 334.3 & 349.8 & 1062.2 & \textbf{1.57} & 6.04 & 14.24 & 39.78 \\
\texttt{html-finance-verify} & 23.2 & 5.7 & 1.8 & 14.4 & 8.8 & 10.9 & \textbf{23.3} & 96.1 & 114.7 & 288.7 & 292.2 & 990.7 & \textbf{0.71} & 6.58 & 14.68 & 40.18 \\
\texttt{jq-data-processing} & 85.2 & 40.7 & 51.9 & 46.6 & 67.4 & 67.5 & 433.2 & 269.7 & 371.5 & 468.8 & 631.7 & 1407.0 & \textbf{3.17} & 7.77 & 14.63 & 40.82 \\
\texttt{log-summary}$^\dagger$ & \textbf{2.2} & 9.0 & -- & 20.1 & 12.1 & 18.8 & \textbf{5.2} & 114.0 & -- & 283.8 & 286.9 & 1047.2 & \textbf{0.65} & 6.09 & 13.90 & 40.52 \\
\texttt{modernize-fortran-build} & 17.4 & 15.6 & 13.2 & 43.9 & 21.6 & 32.7 & \textbf{74.7} & 149.1 & 166.0 & 384.5 & 367.4 & 1173.6 & \textbf{1.64} & 6.18 & 14.36 & 40.38 \\
\texttt{multi-source-data-merger} & 86.6 & 103.8 & 58.9 & 119.7 & 64.0 & 122.1 & 503.1 & 762.4 & 459.1 & 899.4 & 630.5 & 1826.3 & \textbf{8.13} & 10.36 & 17.21 & 40.65 \\
\texttt{organization-json-gen.} & \textbf{24.1} & 31.1 & 24.8 & 47.6 & 33.2 & 50.7 & \textbf{79.7} & 182.4 & 183.6 & 448.0 & 424.1 & 1219.5 & \textbf{1.91} & 5.96 & 14.29 & 39.37 \\
\texttt{parallelize-compute-sq.} & 70.5 & 37.4 & 46.1 & 50.2 & 55.4 & 67.1 & 448.9 & 259.3 & 342.7 & 510.4 & 563.5 & 1393.3 & \textbf{2.91} & 6.47 & 15.13 & 40.66 \\
\texttt{prove-plus-comm} & 100.1 & 47.1 & 37.6 & 61.6 & 52.8 & 48.1 & 679.9 & 382.8 & 356.8 & 584.5 & 604.5 & 1254.5 & \textbf{16.43} & 22.88 & 24.43 & 46.23 \\
\texttt{sqlite-db-truncate} & 22.7 & 26.3 & 20.4 & 34.9 & 30.2 & 51.5 & \textbf{106.8} & 183.5 & 182.4 & 389.3 & 396.0 & 1275.9 & \textbf{1.87} & 6.07 & 13.47 & 40.78 \\
\texttt{tree-directory-parser} & 72.7 & 31.8 & 25.4 & 61.3 & 41.3 & 64.0 & 290.8 & 255.3 & 219.5 & 542.6 & 504.3 & 1364.5 & \textbf{3.33} & 6.00 & 14.26 & 39.99 \\
\midrule
\textbf{Common-task median} & 22.7 & 26.3 & 20.4 & 39.1 & 30.2 & 36.6 & \textbf{79.7} & 149.1 & 166.0 & 384.5 & 369.7 & 1173.6 & \textbf{1.82} & 6.12 & 14.26 & 40.18 \\
\bottomrule
\end{tabular}
\caption{Per-task 128-way Terminal-Bench results under uniform latency (ring-3 Linux compatibility on \sys). All systems run in 32\,GB KVM VMs except \texttt{dsh}* (supplementary 64\,GB VM; in the matched 32\,GB VM, \texttt{dsh} OOMs on \texttt{hello-world} with 0/128 completed lanes and 19 kernel OOM kills). Tasks marked $^\dagger$ had one or more 32\,GB Linux baselines missing within the batch timeout and are omitted from the 17-task common median.}
\label{tab:app-e1}
\end{table*}

\begin{table*}[t]
\centering
\scriptsize
\setlength{\tabcolsep}{3.5pt}
\begin{tabular}{@{}l|rrrrr|rrrrr|rrr@{}}
\toprule
 & \multicolumn{5}{c|}{\textbf{Replay completion time (s)}} & \multicolumn{5}{c|}{\textbf{Host CPU time (s)}} & \multicolumn{3}{c}{\textbf{Peak RSS (GB)}} \\
\textbf{Task (128-way, zero delay)} & \textbf{\sys} & \textbf{Codex} & \textbf{Cdx+R} & \textbf{Claude} & \textbf{Cld+R} & \textbf{\sys} & \textbf{Codex} & \textbf{Cdx+R} & \textbf{Claude} & \textbf{Cld+R} & \textbf{\sys} & \textbf{Codex} & \textbf{Claude} \\
\midrule
\texttt{aimo-airline-departures} & \textbf{3.0} & 9.8 & 4.6 & 21.3 & 11.9 & \textbf{19.3} & 127.3 & 132.2 & 309.5 & 298.0 & \textbf{0.89} & 6.18 & 14.64 \\
\texttt{cancel-async-tasks}$^\dagger$ & 141.5 & -- & 110.0 & -- & 120.5 & 1062.1 & -- & 737.3 & -- & 968.3 & 6.07 & -- & -- \\
\texttt{constraints-scheduling} & \textbf{6.0} & 13.2 & 15.3 & 21.2 & 18.9 & \textbf{42.1} & 156.9 & 151.4 & 306.0 & 383.0 & \textbf{1.21} & 5.99 & 13.10 \\
\texttt{fix-permissions} & 11.0 & 8.9 & 2.8 & 18.5 & 10.5 & \textbf{17.8} & 107.4 & 106.2 & 244.0 & 284.0 & \textbf{0.82} & 6.08 & 13.23 \\
\texttt{flood-monitoring-basic} & \textbf{8.0} & 12.2 & 8.6 & 26.1 & 16.2 & \textbf{56.3} & 128.3 & 143.4 & 302.7 & 351.3 & \textbf{1.50} & 5.96 & 14.47 \\
\texttt{hello-world} & \textbf{0.7} & 7.3 & 1.8 & 16.4 & 10.8 & \textbf{3.0} & 122.5 & 102.4 & 292.1 & 315.1 & \textbf{0.46} & 5.96 & 14.07 \\
\texttt{heterogeneous-dates} & \textbf{3.3} & 9.6 & 5.7 & 20.4 & 14.8 & \textbf{22.1} & 112.8 & 128.4 & 281.9 & 306.4 & \textbf{1.04} & 6.12 & 14.17 \\
\texttt{html-finance-verify} & 25.4 & 5.9 & 1.7 & 10.2 & 10.4 & \textbf{26.3} & 102.8 & 118.6 & 259.1 & 284.8 & \textbf{0.69} & 6.61 & 13.94 \\
\texttt{jq-data-processing} & 77.2 & 48.8 & 42.4 & 55.2 & 59.7 & 435.3 & 265.0 & 359.1 & 466.3 & 548.9 & \textbf{3.16} & 7.75 & 16.44 \\
\texttt{log-summary} & \textbf{1.2} & 8.8 & 2.5 & 18.6 & 11.6 & \textbf{6.5} & 89.2 & 124.5 & 276.2 & 271.4 & \textbf{0.61} & 6.06 & 14.28 \\
\texttt{modernize-fortran-build} & 14.9 & 16.0 & 10.9 & 28.8 & 23.8 & \textbf{69.3} & 163.5 & 180.9 & 355.0 & 400.4 & \textbf{1.81} & 6.87 & 14.63 \\
\texttt{parallelize-compute-sq.} & 56.0 & 31.3 & 36.3 & 58.6 & 48.6 & 371.6 & 264.7 & 311.0 & 480.1 & 529.4 & \textbf{2.71} & 7.76 & 16.12 \\
\texttt{prove-plus-comm}$^\dagger$ & 107.3 & 55.7 & 38.4 & -- & 51.8 & 741.6 & 453.4 & 381.4 & -- & 627.5 & \textbf{16.54} & 25.28 & -- \\
\texttt{sqlite-db-truncate} & \textbf{9.2} & 18.4 & 12.9 & 35.7 & 24.0 & \textbf{65.3} & 169.6 & 169.8 & 401.7 & 390.0 & \textbf{1.33} & 6.16 & 15.00 \\
\midrule
\textbf{Common-task median} & 8.6 & 11.0 & 7.2 & 21.3 & 15.5 & \textbf{34.2} & 127.8 & 137.8 & 304.4 & 333.2 & \textbf{1.12} & 6.14 & 14.38 \\
\bottomrule
\end{tabular}
\caption{Per-task 128-way Terminal-Bench results under zero model delay (ring-3 Linux compatibility on \sys). Tasks marked $^\dagger$ had one or more Linux baselines missing within the batch timeout and are omitted from the common-task median.}
\label{tab:app-e1-none}
\end{table*}

\subsection{Complete Production Trace Replay Matrix}

Table~\ref{tab:app-e3} lists the full production-trace replay metrics across 100, 1,000, 1,723 (original), and 10,000 agents, the 4$\times$ and 16$\times$ arrival-rate compression sweeps at 1,000 agents, and the same-spec QEMU/KVM VM CPU attribution (splitting total QEMU CPU into guest vCPU execution versus \texttt{libslirp} host network callbacks).

\begin{table*}[t]
\centering
\scriptsize
\setlength{\tabcolsep}{4pt}
\begin{tabular}{@{}rrllrrrrr@{}}
\toprule
\textbf{Agents} & \textbf{Rate} & \textbf{System} & \textbf{Environment / RAM} & \textbf{Status} & \textbf{Wake p50 (ms)} & \textbf{Total CPU (s)} & \textbf{Excl.\ slirp (s)} & \textbf{Peak RSS (GB)} \\
\midrule
100 & 1$\times$ & \sys & QEMU VM, 1\,GB & complete & \textbf{0.124} & \textbf{8.5} & -- & \textbf{0.16} \\
100 & 1$\times$ & Codex & Bare host & complete & 42.409 & 29.5 & -- & 1.73 \\
100 & 1$\times$ & Claude Code & Bare host & complete & 39.068 & 40.1 & -- & 1.77 \\
\midrule
1,000 & 1$\times$ & \sys & QEMU VM, 1\,GB & complete & \textbf{0.210} & \textbf{22.0} & 19.5 & \textbf{0.26} \\
1,000 & 1$\times$ & Linux \texttt{asyncio} & QEMU VM, 1\,GB & OOM (0 turns) & -- & -- & -- & 1.06 (OOM) \\
1,000 & 1$\times$ & \sys & QEMU VM, 8\,GB & complete & -- & \textbf{25.9} & \textbf{23.3} & \textbf{0.26} \\
1,000 & 1$\times$ & Linux \texttt{asyncio} & QEMU VM, 8\,GB & complete & -- & 265.6 & 263.3 & 1.88 \\
1,000 & 1$\times$ & Linux \texttt{asyncio} & Bare host (cgroup v2) & complete & 2.408 & 89.4 & -- & 1.94 \\
1,000 & 1$\times$ & \texttt{asyncio} + sandbox & Bare host (cgroup v2) & complete & 3.276 & 71.2 & -- & 2.25 \\
1,000 & 1$\times$ & Codex & Bare host & complete & 89.870 & 319.1 & -- & 16.80 \\
1,000 & 1$\times$ & Claude Code & Bare host & complete & 93.034 & 458.0 & -- & 19.28 \\
1,000 & 1$\times$ & \texttt{dsh} (Node 24) & Bare host (64\,GB cap) & complete & 105.862 & 787.8 & -- & 51.84 \\
\midrule
1,000 & 4$\times$ & \sys & QEMU VM, 1\,GB & complete & \textbf{0.280} & \textbf{17.2} & -- & \textbf{0.20} \\
1,000 & 4$\times$ & Codex & Bare host & complete & 95.014 & 260.8 & -- & 13.20 \\
1,000 & 4$\times$ & Claude Code & Bare host & complete & 108.221 & 387.3 & -- & 14.26 \\
1,000 & 16$\times$ & \sys & QEMU VM, 1\,GB & complete & \textbf{0.393} & \textbf{16.7} & -- & \textbf{0.20} \\
\midrule
1,723 & 1$\times$ & \sys & QEMU VM, 1\,GB & complete & \textbf{0.120} & \textbf{49.0} & 43.4 & \textbf{0.26} \\
1,723 & 1$\times$ & Linux \texttt{asyncio} & QEMU VM, 1\,GB & OOM (0 turns) & -- & -- & -- & 1.07 (OOM) \\
1,723 & 1$\times$ & \sys & QEMU VM, 8\,GB & complete & -- & \textbf{51.0} & \textbf{44.9} & \textbf{0.31} \\
1,723 & 1$\times$ & Linux \texttt{asyncio} & QEMU VM, 8\,GB & complete & -- & 540.2 & 534.3 & 2.50 \\
1,723 & 1$\times$ & \texttt{asyncio} + sandbox & QEMU VM, 8\,GB & capacity fail & -- & -- & -- & -- \\
1,723 & 1$\times$ & Linux \texttt{asyncio} & Bare host (cgroup v2) & complete & 0.016 & 178.0 & -- & 2.90 \\
1,723 & 1$\times$ & \texttt{asyncio} + sandbox & Bare host (cgroup v2) & complete & 0.013 & 148.7 & -- & 3.72 \\
1,723 & 1$\times$ & Codex & Bare host & complete & 38.465 & 763.0 & -- & 38.58 \\
1,723 & 1$\times$ & Claude Code & Bare host & complete & 38.798 & 958.0 & -- & 43.36 \\
1,723 & 1$\times$ & \texttt{dsh} (Node 24) & Bare host (64\,GB cap) & capacity fail & -- & -- & -- & $>$64.0 \\
\midrule
10,000 & 1$\times$ & \sys & QEMU VM, 1\,GB & complete & \textbf{0.180} & \textbf{176.5} & 159.3 & \textbf{0.63} \\
10,000 & 1$\times$ & Linux \texttt{asyncio} & QEMU VM, 1\,GB & OOM (0 turns) & -- & -- & -- & 1.07 (OOM) \\
10,000 & 1$\times$ & \sys & QEMU VM, 32\,GB & complete & -- & \textbf{184.3} & \textbf{166.8} & \textbf{0.71} \\
10,000 & 1$\times$ & Linux \texttt{asyncio} & QEMU VM, 32\,GB & complete & -- & 1,752.3 & 1,736.5 & 7.22 \\
10,000 & 1$\times$ & Linux \texttt{asyncio} & Bare host (cgroup v2) & complete & 9.552 & 548.7 & -- & 9.01 \\
10,000 & 1$\times$ & \texttt{asyncio} + sandbox & Bare host (cgroup v2) & complete & 8.274 & 379.1 & -- & 10.70 \\
10,000 & 1$\times$ & Codex / Claude / \texttt{dsh} & Bare host & capacity fail & -- & -- & -- & -- \\
\bottomrule
\end{tabular}
\caption{Complete production trace replay results (busiest 15-minute window, overlapping tool intervals) across scales, arrival-rate compressions, host baselines, and identical-VM comparisons. Dashes mark metrics not recorded in that run or runs that exceeded memory capacity.}
\label{tab:app-e3}
\end{table*}

\subsection{Complete Mechanism and Ablation Tables}

Table~\ref{tab:app-mech} consolidates all mechanism benchmarks and ablation measurements plotted in Figures~\ref{fig:sleep-wake}--\ref{fig:ablation}, reporting exact p50 and p99 latencies, multicore wake throughput, and disabled-over-full ablation ratios.

\begin{table*}[t]
\centering
\scriptsize
\setlength{\tabcolsep}{3pt}
\begin{tabular}{@{}llrrr@{}}
\toprule
\textbf{Category} & \textbf{Benchmark / Condition} & \textbf{p50 / Full} & \textbf{p99 / Disabled} & \textbf{Comparison / Ratio} \\
\midrule
\multirow{6}{*}{Wake path}
 & Publish-to-wake, 100 agents (\sys vs.\ \texttt{eventfd}) & 267.6\,$\mu$s (vs.\ 4.12\,ms) & 1.86\,ms (vs.\ 8.57\,ms) & 15.4$\times$ faster p50 \\
 & Publish-to-wake, 1,000 agents (\sys vs.\ \texttt{eventfd}) & 390.2\,$\mu$s (vs.\ 37.1\,ms) & 33.8\,ms (vs.\ 75.4\,ms) & 95.2$\times$ faster p50 \\
 & Publish-to-wake, 10,000 agents (\sys vs.\ \texttt{eventfd}) & 604.7\,$\mu$s (vs.\ 344.4\,ms) & 1.65\,ms (vs.\ 683.0\,ms) & 569.6$\times$ faster p50 \\
 & Multicore wake throughput, 1/2/4/8 vCPUs (10k, fan-out 64) & 81/91/152/414\,K/s & max 94--554\,K/s & 5.11$\times$ (1 to 8 vCPUs) \\
 & Crowded wake p99, 100 / 1,000 agents (order ON vs.\ OFF) & 436.9 / 526.9\,$\mu$s & 892.7 / 1,084.8\,$\mu$s & $-51.1\%$ / $-51.4\%$ \\
 & Stream chain tail, 4 jobs/core (order ON vs.\ OFF) & 854.0\,$\mu$s & 917.2\,$\mu$s & $-6.9\%$ ($-15.1\%$ per-seed) \\
\midrule
\multirow{4}{*}{Streams}
 & Native 1,024-iter step vs.\ Linux resident Python & 3.07\,$\mu$s (vs.\ 64.1\,$\mu$s) & 8.03\,$\mu$s (vs.\ 171.7\,$\mu$s) & 20.9$\times$ faster p50 \\
 & Live edge edit effect latency & 7.12\,$\mu$s & 7.12\,$\mu$s & constant-time edge swap \\
 & Per-step execution across 4 / 16 / 64 steps & 2.91 / 2.89 / 2.23\,$\mu$s & 6.04 / 6.36 / 7.40\,$\mu$s & flat with stream length \\
 & Public edge replace across 4 / 16 / 64 steps & 6.40 / 5.82 / 5.72\,$\mu$s & 8.47 / 6.01 / 14.29\,$\mu$s & flat with stream length \\
\midrule
\multirow{6}{*}{Environments}
 & Warm region / local / cross-env call & 0.17 / 4.05 / 8.67\,$\mu$s & 0.37 / 4.83 / 12.69\,$\mu$s & 9.7$\times$ tighter p99 vs.\ Linux \\
 & Linux \texttt{socketpair} IPC reference & 6.14\,$\mu$s & 123.0\,$\mu$s & baseline \\
 & Live rebind / fresh env call & 18.81 / 5.76\,$\mu$s & 36.88 / 13.20\,$\mu$s & active at next boundary \\
 & Miss recovery (8 blocks): command (\sys vs.\ Linux) & 238.4\,$\mu$s (vs.\ 26.03\,ms) & 779.9\,$\mu$s (vs.\ 28.81\,ms) & 109.2$\times$ faster (8 kept) \\
 & Miss recovery (8 blocks): dependency (\sys vs.\ Linux) & 210.4\,$\mu$s (vs.\ 25.99\,ms) & 278.0\,$\mu$s (vs.\ 29.06\,ms) & 123.5$\times$ faster (8 kept) \\
 & Miss recovery (8 blocks): interface (\sys vs.\ Linux) & 221.4\,$\mu$s (vs.\ 24.90\,ms) & 242.5\,$\mu$s (vs.\ 25.66\,ms) & 112.5$\times$ faster (8 kept) \\
\midrule
\multirow{7}{*}{Ablations}
 & Subscription index OFF (10k agents: wake p50 / p99) & 6,168 index lookups & 123.4M linear scans & 1.98$\times$ p50 / 1.28$\times$ p99 \\
 & Subscription-graph ordering OFF (crowded wake p99) & 437--527\,$\mu$s & 893--1,085\,$\mu$s & 2.05$\times$ \\
 & Context prefix sharing OFF (sealed reads / build) & 110.4K reads & 2.87M reads (5.49\,GB) & 26.0$\times$ reads / 1.68$\times$ build \\
 & In-place environment repair OFF (exit-and-restart) & 210--238\,$\mu$s & 24.9--26.0\,ms & 112.5$\times$ (109--124$\times$) \\
 & 10k trace: context sharing OFF (host CPU / wake p99) & 181.5\,s / 11.0\,s & 199.1\,s / 11.0\,s & 1.10$\times$ CPU / 1.00$\times$ p99 \\
 & 10k trace: model I/O pooling OFF (host CPU / conns) & 181.5\,s (259 conns) & 195.9\,s (27,000 conns) & 1.08$\times$ CPU / 104$\times$ conns \\
 & 128-way Terminal-Bench: pooling OFF (zero-delay HTTP) & full pooling & per-call HTTP & 1.00$\times$ med (IQR 0.94--1.02$\times$, 0.27--1.28$\times$) \\
\bottomrule
\end{tabular}
\caption{Complete numerical summary of coordination, program-stream, environment, and ablation measurements.}
\label{tab:app-mech}
\end{table*}

\end{document}